\pdfoutput=1
\documentclass[11pt]{article}
\usepackage[margin=1in]{geometry}
\usepackage{amsmath,amssymb,amsthm,bm}
\usepackage{booktabs}
\usepackage{graphicx}
\usepackage{xcolor}
\usepackage[authoryear,round]{natbib}
\usepackage[colorlinks=true,linkcolor=blue,citecolor=blue,urlcolor=blue]{hyperref}
\usepackage{setspace}
\newcommand{\E}{\mathrm{E}}
\newcommand{\T}{^{\top}}
\newcommand{\bx}{\bm{x}}
\newcommand{\bX}{\bm{X}}
\newcommand{\bbeta}{\bm{\beta}}
\newcommand{\bgamma}{\bm{\gamma}}
\newcommand{\bdelta}{\bm{\delta}}

\title{Power and sample size for quantile regression\\
  with homoscedastic and location--scale errors}
\author{Zhenxian Gong, Bingshu E. Chen\thanks{Corresponding author: Bingshu E. Chen,
  Department of Public Health Sciences, Queen's University, Kingston, Ontario, Canada.
  Email: bingshu.chen@queensu.ca}\\[4pt]
  \small Department of Public Health Sciences, Queen's University, Kingston, Ontario, Canada}
\date{}

\begin{document}
\maketitle

\begin{abstract}
Quantile regression is increasingly used in medical research for skewed or
heteroscedastic outcomes, but methods for planning the sample size
of such studies are not widely available. We develop power and sample size formulas for tests of
one or several quantile regression coefficients at a given quantile.
Our methods cover independent and identically distributed errors and a location--scale model, in which covariate effects vary across quantiles. We give formulas for testing whether an effect differs between two
quantiles, and a variance inflation factor for correlated confounders.
The error density at the quantile of interest can be specified by a parametric
distribution or estimated from pilot residuals.
In 58 of 60 single-coefficient settings, the rank-score test, needing no density
estimate, reached power 0.76 to 0.82 for a target of 0.80. The Wald test with sandwich
standard errors needed up to about 40\% more subjects for heavy-tailed errors in the upper tail. For the same slope, quantile regression at
the median needs as few as half the subjects of least squares for heavy-tailed errors, but
in the tails it can need up to six times as many. The methods are illustrated by planning
a study of the breast cancer diagnostic interval, and are implemented in the R
package {\it power.ctepd}.
\end{abstract}


\section{Introduction}\label{sec:intro}
Quantile regression, as a robust alternative to traditional linear regression,
models the relationship between response quantile and covariates.
Traditional linear regression models have long dominated health research.
Quantile regression offers the possibility to study the effects of covariates at
different quantiles of the response, which are usually the specific research
interests of medical research.
\citet{koenker1978} introduced the concept of quantile regression as a robust
alternative to traditional linear regression models. Instead of the conditional
mean, conditional quantiles of the response are modelled. Hence, it offers
flexibility in choosing points of interest to study the relationship between
response and covariates. Quantile regression coefficient estimates are robust to
outliers in the response and equivariant to monotone transformations of it, and
quantile regression makes no parametric assumption about the distribution of the
error, so it is robust to misspecification of the error distribution
\citep{koenker2005,hao2007}.

Sample size is an important factor in the planning stage of experimental design
and observational studies. In clinical trials and epidemiological studies, the
study sample size has to be defined before recruitment of study subjects starts,
and a reasonable sample size helps lower both the economic and ethical risks
\citep{rohrig2010}. Depending on the purpose of the study, there are two different
criteria that can be used to determine sample size: precision analysis and power
analysis \citep{chow2007}. A precision analysis is based on the theory of point
estimation and the width of the corresponding confidence interval. A power
analysis is based on the theory of hypothesis testing with specific Type I and
Type II error rates.
If the objective is to test a hypothesis, then power analysis should be considered.

A few methods have been developed to calculate sample size using precision
analysis for quantile-based studies, such as reference interval studies
\citep{jennen2005} and covariate-dependent reference quantile curves
\citep{jennen2014}.
Several power-based methods for quantiles have also been developed.
For comparing a median or another quantile between two groups, tests based on the asymptotic
distribution of sample quantiles give sample size formulas
\citep{kosorok1999,shao2009}, recently extended to several quantiles and to
right-censored data \citep{farah2026}. However, these methods do not allow continuous covariates or adjustment.
Building on an earlier version of the present work \citep{gong2016}, \citet{yanuar2018} applied the iid asymptotic variance to a single slope in simple linear quantile regression.
Rank-score tests \citep{gutenbrunner1993,koenker1999} avoid estimating the sparsity in the analysis.
They have the same local power as the Wald test.
Finally, power can always be estimated by simulating data from an assumed model and fitting it
\citep{arnold2011}. This approach is flexible but needs a full data-generating model and gives
no formula that shows how the sample size depends on the design.
To our knowledge, no closed-form sample size method exists for quantile regression with heteroscedastic
errors, for several coefficients, or for comparing the effect of a covariate between two quantiles.
In this paper, we propose a set of methods for quantile regression based on power analysis.

The asymptotic theory we use is not new. The normal limit of the quantile regression estimator is due to \citet{koenker1978} for iid errors and to \citet{hendricks1992} for non-iid errors. The sample size formulas follow by standard Wald arguments. Our contribution is to turn these results into a practical design method for health studies. We give power and sample size formulas for testing one or several coefficients at a given quantile with closed forms for common covariate distributions. We also give formulas for testing whether a covariate effect differs between two quantiles and for adjusting for correlated confounders. We further show how to specify the sparsity at the design stage from a parametric error distribution, published quantiles or pilot data. An extensive simulation study shows which analysis the design targets and how much to inflate the sample size for it, quantifies the efficiency of quantile regression relative to least squares, and shows that shortcuts based on the least squares sample size can be wrong by a factor of two or more. The methods are implemented in an R package that also gives the power of a test for a given sample size \citep{powerctepd}. An earlier version of this work appeared in a master's thesis report \citep{gong2016}.

The remainder of this paper is organized as follows. Section~\ref{sec:model}
reviews the asymptotic distribution of the quantile regression estimator and discusses
the sparsity. Section~\ref{sec:power} presents the derivation of the power and sample
size formulas for one or several coefficients at a given quantile and for equal slopes
at two quantiles. Section~\ref{sec:sim} reports simulation results to justify the performance
of the methods. Section~\ref{sec:example} gives an illustrative example with an
adjustment for confounders. Section~\ref{sec:software} describes the software.
Section~\ref{sec:discussion} gives a brief conclusion and discussion, and the Appendix
gives derivations. Additional simulation results are in the Supplementary Material.

\section{Quantile regression models}\label{sec:model}

\subsection{Notation and asymptotic distribution}\label{sec:asym}
Let $Y$ be the response variable and $\bX=(1,X_1,\dots,X_q)\T$ the covariate
vector. Let $F_Y(y\mid\bx)=P(Y\le y\mid\bX=\bx)$ be the conditional distribution
function of $Y$ given $\bX=\bx$. The $\tau$-th conditional quantile of $Y$ is
\[
  Q_Y(\tau\mid\bx)=\inf\{y: F_Y(y\mid\bx)\ge\tau\},\qquad 0<\tau<1 .
\]
Instead of the conditional mean, the linear quantile regression model
\citep{koenker1978} models the conditional quantile of the response as a linear
function of the covariates,
\begin{equation}\label{eq:qr}
  Q_Y(\tau\mid\bx)=\bx\T\bbeta(\tau),\qquad
  \bbeta(\tau)=\{\beta_0(\tau),\beta_1(\tau),\dots,\beta_q(\tau)\}\T .
\end{equation}
Equivalently, $Y=\bX\T\bbeta(\tau)+\varepsilon$, where the error $\varepsilon$
has $\tau$-th conditional quantile equal to 0. For observations
$(y_i,\bx_i)$, $i=1,\dots,n$, the quantile regression coefficients are estimated
by minimizing the sum of asymmetrically weighted absolute residuals,
$\hat\bbeta(\tau)=\arg\min_{\bm b}\sum_{i=1}^n\rho_\tau(y_i-\bx_i\T\bm b)$, with
check function $\rho_\tau(u)=u\{\tau-I(u<0)\}$.

\citet{koenker2005} discusses asymptotic results for quantile regression with
independently and identically distributed (iid) errors and with non-iid errors.
For iid errors $\varepsilon_i$ with cumulative
distribution function (CDF) $F(\cdot)$ and probability density function (pdf)
$f(\cdot)$, with $f(F^{-1}(\tau))>0$, \citet{koenker1978}
showed that the asymptotic distribution of the quantile regression estimator has
the form
\begin{equation}\label{eq:iid}
  \sqrt n\{\hat\bbeta(\tau)-\bbeta(\tau)\}\xrightarrow{d}
  N\!\left(\bm 0,\ \frac{\tau(1-\tau)}{f(F^{-1}(\tau))^2}\,D_0^{-1}\right),
\end{equation}
where $D_0=\E(\bX\bX\T) = \lim_{n\to\infty}n^{-1}\sum_i\bx_i\bx_i\T$ is a positive definite matrix.
Under this model only the intercept depends on $\tau$, so the effect of a covariate is the same at every quantile.
We refer to it as the homoscedastic (iid) model.

When the errors do not have common distributions, \citet{koenker2005} shows that
the asymptotic distribution of the estimator has the form
\begin{equation}\label{eq:noniid}
  \sqrt n\{\hat\bbeta(\tau)-\bbeta(\tau)\}\xrightarrow{d}
  N\!\left(\bm 0,\ \tau(1-\tau)\,H^{-1}D_0H^{-1}\right),\qquad
  H=\lim_{n\to\infty}n^{-1}\sum_{i=1}^n f_i(\xi_i)\,\bx_i\bx_i\T,
\end{equation}
where $f_i$ is the conditional density of $Y$ given $\bX=\bx_i$ and
$\xi_i=\bx_i\T\bbeta(\tau)$ is its $\tau$-th conditional quantile.
Equation \eqref{eq:noniid} reduces to \eqref{eq:iid} when the errors are iid, since then
$f_i(\xi_i)=f(F^{-1}(\tau))$ for all $i$ and $H=f(F^{-1}(\tau))D_0$.

The pdfs $f_i(\xi_i)$ in \eqref{eq:noniid} are unknown at the design stage, so
for sample size calculation we consider the location--scale model
$Y=\bX\T\bbeta+h(\bX)\,\varepsilon$ with scale $h(\bX)=\bX\T\bgamma>0$ and
$\varepsilon$ independent of $\bX$ with distribution $F$. Then
$\bbeta(\tau)=\bbeta+\bgamma F^{-1}(\tau)$, so slopes vary with $\tau$, and
$f_i(\xi_i)=f(F^{-1}(\tau))/\bx_i\T\bgamma$. Substituting into \eqref{eq:noniid}
\citep{hendricks1992} gives
\begin{equation}\label{eq:ls}
  \sqrt n\{\hat\bbeta(\tau)-\bbeta(\tau)\}\xrightarrow{d}
  N\!\left(\bm 0,\ \frac{\tau(1-\tau)}{f(F^{-1}(\tau))^2}\,D_1^{-1}D_0D_1^{-1}\right),
  \qquad D_1=\E\!\left(\frac{\bX\bX\T}{\bX\T\bgamma}\right),
\end{equation}
which reduces to \eqref{eq:iid} when $\bgamma=(1,0,\dots,0)\T$.
We use a scale that is linear in the covariates because this is the form under which the
linear model \eqref{eq:qr} holds at every quantile at once: the conditional quantile
$\bx\T\bbeta+(\bx\T\bgamma)F^{-1}(\tau)$ is linear in $\bx$ for all $\tau$
\citep{koenker2005}. A log-linear scale $\exp(\bx\T\bgamma)$, which is positive for all
$\bx$, would make the conditional quantiles nonlinear in a continuous covariate, so that the
linear quantile regression fitted in the analysis would be misspecified at every quantile
other than the one at which $F^{-1}(\tau)=0$. The price is that $h(\bX)>0$ is needed on the
support of $\bX$, so a covariate with unbounded support is truncated
(Section~\ref{sec:D}). The overall level of $\bgamma$ is not identified separately from
the scale of $\varepsilon$; how to fix it at the design stage is discussed in
Sections~\ref{sec:hetero} and~\ref{sec:design}.

The results \eqref{eq:iid}--\eqref{eq:ls} hold for independent observations under the
following conditions \citep[Section~4.2]{koenker2005}:
(A1) the conditional distribution functions $F_i$ of $Y$ given $\bX=\bx_i$ are
absolutely continuous, with densities $f_i$ that are continuous, and uniformly bounded
away from 0 and $\infty$, in a neighbourhood of the quantiles $\xi_i=\bx_i\T\bbeta(\tau)$;
(A2) $n^{-1}\sum_i\bx_i\bx_i\T\to D_0$ and $n^{-1}\sum_if_i(\xi_i)\bx_i\bx_i\T\to H$,
with $D_0$ and $H$ positive definite, and $\max_i\|\bx_i\|/\sqrt n\to0$.
For the location--scale model, (A1) holds when $f$ is continuous and positive at
$F^{-1}(\tau)$ and the scale $h(\bX)=\bX\T\bgamma$ is bounded away from 0 and $\infty$ on
the support of $\bX$, and (A2) holds when $\bX$ has finite second moments and $D_0$ is
positive definite, i.e.\ no covariate term is a linear combination of the others; then
$H=f(F^{-1}(\tau))D_1$ with $D_1$ positive definite. The covariates in
Section~\ref{sec:D} are bounded (after truncation for the normal), so these conditions
reduce to $h(\bX)>0$ on the support and a non-degenerate covariate.

\subsection{Example: A single covariate}\label{sec:D}
Consider one covariate, $\bX=(1,X)\T$, with $\mu=\E(X)$, $\sigma_X^2=\mathrm{Var}(X)$, and
scale $h(X)=\bX\T\bgamma=\gamma_0+\gamma_1X>0$ on the support of $X$. Then
\[
  D_0=\begin{pmatrix}1&\mu\\ \mu&\mu^2+\sigma_X^2\end{pmatrix},\qquad
  D_1=\begin{pmatrix}\psi_0&\psi_1\\ \psi_1&\psi_2\end{pmatrix},\qquad
  \psi_k=\E\!\left(\frac{X^k}{h(X)}\right).
\]
Since $X=\{h(X)-\gamma_0\}/\gamma_1$ for $\gamma_1\ne0$, the moments satisfy
\begin{equation}\label{eq:mrec}
  \psi_1=\frac{1-\gamma_0\psi_0}{\gamma_1},\qquad \psi_2=\frac{\mu-\gamma_0\psi_1}{\gamma_1},
\end{equation}
so only $\psi_0=\E(1/h(X))$ is needed.
The slope element of $D_1^{-1}D_0D_1^{-1}$ is given by
\begin{equation}\label{eq:V22}
  \left(D_1^{-1}D_0D_1^{-1}\right)_{11}
  =\frac{(\psi_1-\mu \psi_0)^2+\sigma_X^2\psi_0^2}{(\psi_0\psi_2-\psi_1^2)^2},
\end{equation}
and the variance of the slope is $\tau(1-\tau)f(F^{-1}(\tau))^{-2}$ times
\eqref{eq:V22}. Under iid errors, $\bgamma=(1,0)\T$, $\psi_k=\E(X^k)$, and
\eqref{eq:V22} reduces to $1/\sigma_X^2$.

For a binary covariate, with $P(X=1)=p$, $\mu=p$ and $\sigma_X^2=p(1-p)$. Let
$h_0=\gamma_0$ and $h_1=\gamma_0+\gamma_1$ be the scales in the two groups. Then
$\psi_0=(1-p)/h_0+p/h_1$ and $\psi_1=\psi_2=p/h_1$, and \eqref{eq:V22} becomes
\begin{equation}\label{eq:binsig}
  \left(D_1^{-1}D_0D_1^{-1}\right)_{11}=\frac{h_0^2}{1-p}+\frac{h_1^2}{p},
\end{equation}
the variance of a difference of two sample quantiles; with
$f_g=f(F^{-1}(\tau))/h_g$ this is \eqref{eq:binvar} in Section~\ref{sec:example}.
At a single quantile this needs only the two densities $f_0$ and $f_1$ at the quantile, and
any two densities can be written as $f_g=f(F^{-1}(\tau))/h_g$. For a binary covariate the
location--scale model is therefore saturated: the result holds for any two group
distributions, and the model is a real assumption only for a continuous covariate.

For a uniform covariate $X\sim U(a,b)$, $\mu=(a+b)/2$,
$\sigma_X^2=(b-a)^2/12$, and $h(X)>0$ on $[a,b]$ requires $h(a)>0$ and $h(b)>0$. Then
\[
  \psi_0=\frac{1}{b-a}\int_a^b\frac{dx}{\gamma_0+\gamma_1x}
     =\frac{\log(h(b)/h(a))}{\gamma_1(b-a)},
\]
and $\psi_1$, $\psi_2$ follow from \eqref{eq:mrec}.

For a normal covariate $X\sim N(\mu,\sigma_X^2)$ with $\gamma_1\ne0$, $h(X)$
is negative with positive probability, so the location--scale model is not defined
on the whole support, and $\E(1/h(X))$ does not exist.
We consider $X$ to be a truncated normal in the interval $[\mu-c\sigma_X,\mu+c\sigma_X]$,
with $c$ such that $h(X)>0$ on this interval (e.g.\ $c=3$).
The truncated variance is
$\sigma_X^2\{1-2c\phi(c)/(2\Phi(c)-1)\}$, $\psi_0$ has no closed form and is computed by
one-dimensional numerical integration,
\[
  \psi_0=\frac{1}{2\Phi(c)-1}\int_{\mu-c\sigma_X}^{\mu+c\sigma_X}
      \frac{\phi((x-\mu)/\sigma_X)}{\sigma_X(\gamma_0+\gamma_1x)}\,dx.
\]
In practice $\bgamma$ should be such that
$P(h(X)\le0)$ is negligible under the untruncated normal, and then the choice of $c$
has little effect.
These expressions agree with Monte Carlo evaluation of $D_0$ and $D_1$ (see Section~S1 of the
Supplementary Material for details).

\subsection{The sparsity}\label{sec:sparsity}
In equation \eqref{eq:iid}, we have the following quantity
\[
s(\tau)=\frac{1}{f(F^{-1}(\tau))}=\frac{d F^{-1}(\tau)}{d\tau},
\]
which is known as the sparsity function \citep{tukey1965,koenker2005}. It is
the derivative of the quantile function: the change in the quantile of the error for a
small change in $\tau$.
When observations are dense, the quantile changes little with $\tau$ and the sparsity is small.
When observations are sparse, the sparsity is large.
The quantity in equation \eqref{eq:iid} is given by $\tau(1-\tau)s(\tau)^2D_0^{-1}$.
The variance of $\hat\bbeta(\tau)$, and the sample size, are proportional to $\tau(1-\tau)s(\tau)^2$.
For symmetric error distributions
such as the normal, $s(\tau)$ grows faster than $\tau(1-\tau)$ shrinks towards the
tails, so a quantile regression effect at $\tau=0.9$ needs more subjects than the same
effect at the median. For skewed errors such as the log-gamma distribution with shape $k$ below about 7
($\sigma>0.38$, including $k=1$ in Table~\ref{tab:prelim}), the same effect needs fewer
subjects at $\tau=0.75$ than at the median; for larger $k$ the error is nearly normal and
the order is reversed.

In order to calculate the variance of $\hat\bbeta(\tau)$, assumptions for the error
distribution are necessary. Even though such assumptions are not essential in quantile
regression, they are necessary for sample size calculation, since the quantity
$f(F^{-1}(\tau))^2$ is required. Three parametric distributions are offered: normal,
Cauchy and gamma. In general, the normal distribution can be used when the data are
symmetric and bell-shaped with $s(\tau)=\sigma/\phi(\Phi^{-1}(\tau))$.
For data with heavy tails, the Cauchy distribution is recommended with $F^{-1}(\tau)=\sigma\tan(\pi(\tau-1/2))$ and $s(\tau)=\pi\sigma/\sin^2(\pi\tau)$.
When outcomes are positive and skewed, a gamma distribution is used on the log scale, $\log Y=\bX\T\bbeta+\varepsilon$ with $\varepsilon=\log U-\log u_\tau$, where $U\sim\mathrm{Gamma}(k,1/k)$ (shape $k$, scale $1/k$), $k=1/\sigma^2$, and $u_\tau$ is the $\tau$-th quantile of $U$.
The density of $\varepsilon$ at 0 is $u_\tau f_U(u_\tau)$, so $s(\tau)=1/\{u_\tau f_U(u_\tau)\}$.

When there is not enough previous information to make a parametric assumption for the
error distribution, researchers often conduct a small pilot study to inform the design
of the larger study. In this scenario, residuals $e_1,\dots,e_r$ from the pilot study are
available, and kernel smoothing can be used to estimate the sparsity. Let $K(\cdot)$ be a
kernel cumulative distribution function and $\kappa(\cdot)$ the kernel density. The estimated
distribution and density functions of the error are
\[
  \hat F(e)=\frac1r\sum_{i=1}^rK\!\left(\frac{e-e_i}{b}\right),\qquad
  \hat f(e)=\frac{1}{rb}\sum_{i=1}^r\kappa\!\left(\frac{e-e_i}{b}\right),
\]
where $b$ is the bandwidth, and $\hat s(\tau)=1/\hat f(\hat F^{-1}(\tau))$. The default
kernel is standard normal, $K=\Phi$ and $\kappa=\phi$. B-spline kernels of order $j=1,\dots,4$
(uniform, triangular, quadratic and cubic) are also available, with
\[
  K_j(x)=\frac{1}{j!}\sum_{\nu=0}^{j}(-1)^\nu\binom{j}{\nu}\Bigl(x-\nu+\frac j2\Bigr)_+^{j},\qquad
  \kappa_j(x)=\frac{1}{(j-1)!}\sum_{\nu=0}^{j}(-1)^\nu\binom{j}{\nu}\Bigl(x-\nu+\frac j2\Bigr)_+^{j-1},
\]
where $(u)_+=\max(u,0)$. Small bandwidth results in under-smoothing, whereas large
bandwidth causes over-smoothing. The default bandwidth used in our R package {\it power.ctepd} is Silverman's rule
\citep{silverman1986},
\[
  b=0.9\min(\hat\sigma,\mathrm{IQR}/1.34)\,r^{-1/5},
\]
with
$\hat\sigma$ and IQR the standard deviation and interquartile range of the residuals.
Alternatively, the sparsity can be estimated by the difference quotient
$\hat s(\tau)=\{\hat Q(\tau+\Delta)-\hat Q(\tau-\Delta)\}/(2\Delta)$ of the sample quantiles of the
residuals, with the bandwidth $\Delta$ given by \citet{hall1988}.
A sparsity estimated from a small pilot is itself
uncertain, and since the sample size is proportional to $s(\tau)^2$, an error of 10\% in
$\hat s(\tau)$ changes $n$ by about 20\%. A conservative choice is to plan with the
bootstrap upper 80\% confidence limit of $s(\tau)$, computed from resamples of the pilot
residuals as in Section~\ref{sec:pilot}.
One can also report the sample size over a range of plausible $s(\tau)$ values.
If the pilot residuals come from a heteroscedastic distribution,
then $\hat s(\tau)$ estimates the sparsity of the marginal error
distribution, which is close to the sparsity at the covariate mean when the scale varies
moderately.

\section{Power and sample size}\label{sec:power}
\subsection{Testing coefficients at a given quantile}\label{sec:onetau}
In general, we can test $H_0\colon\beta_j(\tau)=0$ for any $0\le j\le q$, usually
with $j\ge1$ since the intercept $\beta_0(\tau)$ is not the coefficient of interest.
For a single coefficient the hypotheses are
\[
  H_0\colon\beta_j(\tau)=0\qquad\text{versus}\qquad H_1\colon\beta_j(\tau)=\delta\ne0 .
\]
For the purpose of sample size calculation, the value of $\delta$ is usually assumed
to be known. For example, in clinical studies $\delta$ is considered to be a
clinically meaningful effect size. It is chosen either based on previous studies or
clinical background.

Write $V=\tau(1-\tau)s(\tau)^2\Sigma$ for the asymptotic covariance matrix of
$\sqrt n\{\hat\bbeta(\tau)-\bbeta(\tau)\}$, with $\Sigma=D_0^{-1}$ under
\eqref{eq:iid} or $\Sigma=D_1^{-1}D_0D_1^{-1}$ under \eqref{eq:ls}.
If we would like to test several coefficients, let $\bbeta_m(\tau)$ be a subset of
$m\le q$ coefficients of $\bbeta(\tau)$, and let $V_m$ be the corresponding
$m\times m$ submatrix of $V$. The hypotheses are
\[
  H_0\colon\bbeta_m(\tau)=\bm 0\qquad\text{versus}\qquad
  H_1\colon\bbeta_m(\tau)=\bdelta_m\ne\bm 0 .
\]
By equation \eqref{eq:iid} or \eqref{eq:ls},
$\sqrt n\{\hat\beta_j(\tau)-\beta_j(\tau)\}$ is asymptotically $N(0,V_{jj})$, where
$V_{jj}$ is the $(j,j)$ element of $V$, with rows and columns indexed from 0 so that the
intercept is $j=0$. The test statistic for a single
coefficient is
\[
  T=\frac{\hat\beta_j(\tau)}{\sqrt{V_{jj}/n}},
\]
which has an approximate standard normal distribution under $H_0$ and,
under $H_1$, an approximate $N(\sqrt n\,\delta/\sqrt{V_{jj}},\,1)$ distribution.
For several coefficients, the Wald statistic is
\[
  T_m=n\,\hat\bbeta_m(\tau)\T V_m^{-1}\hat\bbeta_m(\tau).
\]
Under $H_0$, $T_m$ has an approximate $\chi^2_m$ distribution. Under $H_1$,
$\sqrt n\,\hat\bbeta_m(\tau)$ is approximately $N(\sqrt n\,\bdelta_m,V_m)$, so
$\sqrt n\,V_m^{-1/2}\hat\bbeta_m(\tau)$ is approximately
$N(\sqrt n\,V_m^{-1/2}\bdelta_m,I_m)$, and $T_m$ has an approximate non-central
$\chi^2_m(\lambda)$ distribution with non-centrality parameter
$\lambda=n\,\bdelta_m\T V_m^{-1}\bdelta_m$.

For a two-sided test at level $\alpha$, the power of the test for a single coefficient
is approximately
\begin{equation}\label{eq:power1}
  1-\Phi\!\left(z_{1-\alpha/2}-\frac{\sqrt n\,|\delta|}{\sqrt{V_{jj}}}\right)
  +\Phi\!\left(-z_{1-\alpha/2}-\frac{\sqrt n\,|\delta|}{\sqrt{V_{jj}}}\right),
\end{equation}
and ignoring the second, negligible term, the sample size for power $1-\eta$, where $\eta$ is the type II error, is
\begin{equation}\label{eq:n1}
  n=\frac{V_{jj}\,(z_{1-\alpha/2}+z_{1-\eta})^2}{\delta^2}.
\end{equation}
For a one-sided test, $z_{1-\alpha/2}$ is replaced by $z_{1-\alpha}$. Given $\delta$,
$\alpha$ and $\eta$, the only unknown quantity in \eqref{eq:n1} is $V_{jj}$, which is
determined by the covariate distribution through $D_0$ (and $D_1$), and by the error
distribution through the sparsity $s(\tau)$.

For several coefficients, the sample size is found by setting the
$(1-\alpha)$-th quantile of $\chi^2_m$ equal to the $\eta$-th quantile of
$\chi^2_m(\lambda)$, that is, $n$ solves
\begin{equation}\label{eq:nm}
  P(\chi^2_m(n\,\bdelta_m\T V_m^{-1}\bdelta_m)>\chi^2_{m,1-\alpha})=1-\eta .
\end{equation}
Formulas \eqref{eq:power1}--\eqref{eq:nm} are the main results. In practice the
test statistics use an estimated sparsity, and the {\it quantreg} package refers $T$ to a
$t$ distribution with $(n-q-1)$ degrees of freedom, where $q$ is the number of
covariate terms. As a heuristic small-sample adjustment, under the alternative $T$ can be
approximated by a non-central $t$ distribution with $(n-q-1)$ degrees of freedom and
non-centrality $\sqrt n\,\delta/\sqrt{V_{jj}}$, and $T_m/m$ by a non-central
$F_{m,\,n-q-1}(\lambda)$ distribution.
Since $n$ is in both the degrees of freedom
and the non-centrality parameter, there is no closed form to find $n$.
The function \texttt{power.rq.test} in our R package solves for $n$ numerically.
The adjustment adds only a
few subjects to \eqref{eq:n1} and \eqref{eq:nm}. It has no formal justification, since
with an estimated sparsity $T$ is not $ t$-distributed. It also does not account for the
variability of the estimated sparsity, which will be examined in simulations (Section~\ref{sec:sim}).
The formulas give the power of a Wald test that uses the true asymptotic variance.
In the analysis, the variance is estimated; therefore, the choice of standard error or test matters.
Based on the simulations, we will give our recommendation in Section~\ref{sec:recommend}.

\subsection{Testing equal slopes at two quantiles}\label{sec:twotau}
Under iid errors the slopes are the same at every quantile. A question of interest is
often whether the effect of a covariate differs between two quantiles
$\tau_1<\tau_2$, for example whether a treatment shortens the upper tail of a
waiting time more than its median. The hypotheses are
\[
  H_0\colon\beta_j(\tau_1)=\beta_j(\tau_2)\qquad\text{versus}\qquad
  H_1\colon\beta_j(\tau_2)-\beta_j(\tau_1)=\delta\ne0 .
\]
Under the regularity conditions of Section~\ref{sec:asym}, the estimators at the two
quantiles are jointly asymptotically normal, with
\[
  \mathrm{Cov}\bigl[\sqrt n\{\hat\bbeta(\tau_k)-\bbeta(\tau_k)\},\,
  \sqrt n\{\hat\bbeta(\tau_l)-\bbeta(\tau_l)\}\bigr]
  =\{\min(\tau_k,\tau_l)-\tau_k\tau_l\}\,H(\tau_k)^{-1}D_0H(\tau_l)^{-1},
\]
where $H(\tau_k)$ is $H$ in \eqref{eq:noniid} at $\tau_k$ \citep[Section~4.2]{koenker2005}.
Under the location--scale model, $H(\tau_k)=D_1/s(\tau_k)$, so all the covariances are
multiples of $\Sigma=D_1^{-1}D_0D_1^{-1}$, and the slope difference
$\hat\beta_j(\tau_2)-\hat\beta_j(\tau_1)$ has asymptotic variance $\Sigma_{jj}\,\omega^2/n$,
with
\[
  \omega^2=\tau_1(1-\tau_1)s(\tau_1)^2+\tau_2(1-\tau_2)s(\tau_2)^2
  -2\tau_1(1-\tau_2)s(\tau_1)s(\tau_2).
\]
The test statistic is $T=\{\hat\beta_j(\tau_2)-\hat\beta_j(\tau_1)\}/
(\Sigma_{jj}\omega^2/n)^{1/2}$, which is approximately $N(0,1)$ under $H_0$ and
$N(\sqrt n\,\delta/(\Sigma_{jj}\omega^2)^{1/2},1)$ under $H_1$, and the sample size is
\begin{equation}\label{eq:ntwo}
  n=\frac{\Sigma_{jj}\,\omega^2\,(z_{1-\alpha/2}+z_{1-\eta})^2}{\delta^2}.
\end{equation}
Formula \eqref{eq:ntwo} uses the location--scale model only through the covariance. In
general, the variance of $\sqrt n\{\hat\beta_j(\tau_2)-\hat\beta_j(\tau_1)\}$ is the
$(j,j)$ element of
\begin{equation}\label{eq:twogen}
  \begin{split}
  &\tau_1(1-\tau_1)H(\tau_1)^{-1}D_0H(\tau_1)^{-1}+\tau_2(1-\tau_2)H(\tau_2)^{-1}D_0H(\tau_2)^{-1}\\
  &\quad-\tau_1(1-\tau_2)\bigl\{H(\tau_1)^{-1}D_0H(\tau_2)^{-1}+H(\tau_2)^{-1}D_0H(\tau_1)^{-1}\bigr\},
  \end{split}
\end{equation}
which requires the conditional densities at both quantiles for every covariate value,
and \eqref{eq:ntwo} is the special case $H(\tau_k)=D_1/s(\tau_k)$. For a binary covariate,
\eqref{eq:twogen} needs only the densities of the outcome in the two groups,
$f_{g}(\tau_k)$ at the $\tau_k$-th quantile of group $g=0,1$, and becomes
\[
  \sum_{g=0,1}\frac{1}{p_g}\left\{\frac{\tau_1(1-\tau_1)}{f_g(\tau_1)^2}
  +\frac{\tau_2(1-\tau_2)}{f_g(\tau_2)^2}-\frac{2\tau_1(1-\tau_2)}{f_g(\tau_1)f_g(\tau_2)}\right\},
\]
with $p_1=p$ and $p_0=1-p$, the variance of a difference of differences of sample
quantiles of two groups. It can be used with any distributions in the two groups, for
example fitted to published quantiles as in the application (Section~\ref{sec:example}).
For a continuous covariate we use the location--scale model, and the sample size should be
regarded as approximate when the spread of the outcome does not change linearly with
the covariate.
In the location--scale model $\delta=\gamma_j\{F^{-1}(\tau_2)-F^{-1}(\tau_1)\}$, so the
slope difference to be detected can be specified either directly or through $\gamma_j$.
For example, with a binary covariate, $p=0.5$, normal errors, $\bgamma=(1,0.5)\T$,
$\tau_1=0.25$ and $\tau_2=0.75$, we have $\delta=0.674$, $\omega^2=2.48$,
$\Sigma_{11}=h_0^2/(1-p)+h_1^2/p=6.5$, and \eqref{eq:ntwo} gives $n=278$ for 80\% power
at $\alpha=0.05$.
The simulated power is given in Section~\ref{sec:simtwo}.

\subsection{Efficiency relative to least squares}
\begin{figure}[ht]
\centering
\includegraphics[width=\textwidth]{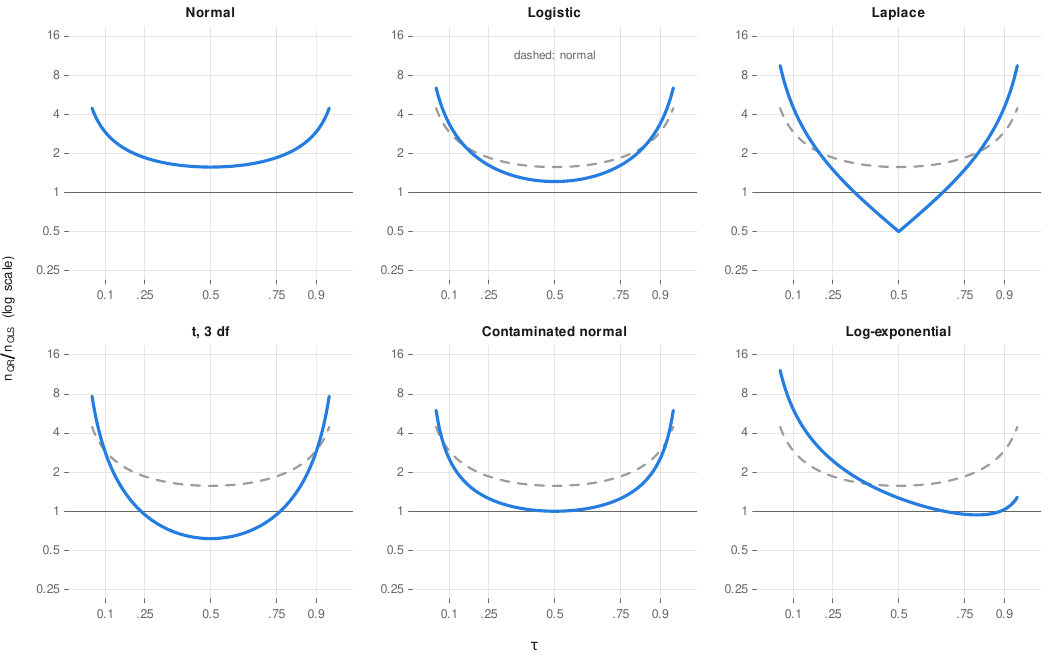}
\caption{Ratio of sample sizes $n_{\mathrm{QR}}/n_{\mathrm{OLS}}$ in \eqref{eq:are} for the
same slope under iid errors, against $\tau$ (log scale). Dashed (all panels except Normal): normal errors, for reference. Contaminated normal: $0.9N(0,1)+0.1N(0,9)$; log-exponential: $\log U$ with $U$
standard exponential (log-gamma error with shape 1). The values at
$\tau=0.1,0.25,0.5,0.75,0.9$ are in Table~S7 of the Supplementary Material.}
\label{fig:are}
\end{figure}

Under location--scale errors, the slopes of quantile regression at different $\tau$ and of least squares are different quantities; therefore, the efficiency comparison applies to iid errors only.
For iid errors with variance $\sigma^2$, the ratio of sample sizes between quantile regression and
least squares for the same slope is given by
\begin{equation}\label{eq:are}
  \frac{n_{\mathrm{QR}}}{n_{\mathrm{OLS}}}=\frac{\tau(1-\tau)}{f(F^{-1}(\tau))^2\sigma^2},
\end{equation}
which is $\pi/2$ at the median under a normal error distribution.
Figure~\ref{fig:are} shows this ratio for several error distributions,
as a rule of thumb for planning. Values below 1 mean that quantile regression needs
fewer subjects than least squares to detect the same slope. Under normal errors,
quantile regression needs at least 57\% more subjects, and about three times as many at
$\tau=0.1$ or 0.9. For heavy-tailed errors (Laplace, $t_3$, contaminated normal),
median regression is as efficient as or more efficient than least squares, although
for sharply peaked errors such as the Laplace the gain is smaller in moderate samples than
\eqref{eq:are} suggests: in a simulation check (Section~S3 of the Supplementary Material),
median regression with $n_{\mathrm{QR}}=100$ for Laplace errors had power 0.63 against 0.80
for least squares with $n_{\mathrm{OLS}}=200$; and for
the skewed log-exponential error the upper quantiles are estimated about as precisely
as the mean.
With Cauchy errors the variance is infinite and least squares is not consistent.
Its slope is a weighted sum of the errors, which is again Cauchy with a scale that does not shrink as $n$ grows.
Therefore, a study with 1000 subjects gives hardly more precision than 10 subjects.
Quantile regression needs only $f(F^{-1}(\tau))>0$; its variance decreases as $1/n$ and \eqref{eq:n1} applies. For outcomes with very heavy tails, a design based on least squares can fail where one based on quantile regression does not.

\subsection{Heteroscedasticity models}\label{sec:hetero}
Under the location--scale model the error scale $h(\bX)$ changes with the covariate, and
the iid formula \eqref{eq:iid} with a single error scale ignores this. How much that matters
depends on which single scale is used. If the iid formula uses the error scale at the
covariate mean, $h(\mu)$, the ratio of the location--scale to the iid sample size for a
single covariate is
\[
  R=\frac{\sigma_X^2}{h(\mu)^2}\left(D_1^{-1}D_0D_1^{-1}\right)_{11}.
\]
For a binary covariate, by \eqref{eq:binsig} and $h(\mu)=(1-p)h_0+ph_1$,
\begin{equation}\label{eq:Rbin}
  R=\frac{p\,h_0^2+(1-p)\,h_1^2}{\{(1-p)h_0+p\,h_1\}^2}.
\end{equation}
Table~\ref{tab:Rbin} gives $R$ for several allocations and ratios of spreads. Under equal
allocation $R$ is close to 1 (1.04, 1.11 and 1.25 for $h_1/h_0=1.5$, 2 and 3), but with
unequal allocation it can be far from 1: when the smaller group is the noisier one, the iid
sample size must be multiplied by up to 3.8, and when the larger group is the noisier one,
the iid formula overestimates the sample size by up to 2.6 times. For a symmetric
continuous covariate, $R$ is slightly below 1, so the iid formula with the scale at the mean
is slightly conservative: for a uniform covariate $R=0.99$, 0.98, 0.95 and 0.89 when $h$
changes by a factor of 1.5, 2, 3 and 5 over the range of $X$, and for a normal covariate
$R=0.97$ and 0.89 when $h(\mu+\sigma_X)/h(\mu-\sigma_X)=1.22$ and 1.5. In the 48
location--scale settings of Section~\ref{sec:sim}, $R$ was between 0.95 and 1.04.

If instead the error scale is taken at $X=0$, as when the scale is written as
$h(X)=1+\gamma_1X$ and $\sigma$ is called the error scale, the iid formula gave 1.27 to
3.89 times too few subjects in the same settings. This is because the scale at $X=0$ is
smaller than the typical scale in the data, not because of heteroscedasticity. At the
design stage, the spread of the errors should therefore be specified at the centre of the
covariate distribution (Section~\ref{sec:design}). The location--scale formula then matters
most for a binary covariate with unequal allocation and unequal spreads, and for a
continuous covariate whose scale nearly vanishes at one end of its range.

\begin{table}[ht]
\centering
\caption{Ratio $R$ in \eqref{eq:Rbin} of the location--scale to the iid sample size for a
binary covariate, with the iid formula using the error scale at the covariate mean.
$p=P(X=1)$; $h_1/h_0$: ratio of the error scales in the groups $X=1$ and $X=0$.}
\label{tab:Rbin}
\begin{tabular}{rrrr}
\toprule
 & \multicolumn{3}{c}{$h_1/h_0$}\\
\cmidrule(lr){2-4}
$p$ & 1.5 & 2 & 3\\
\midrule
0.2 & 1.65 & 2.36 & 3.78\\
0.3 & 1.42 & 1.83 & 2.58\\
0.5 & 1.04 & 1.11 & 1.25\\
0.7 & 0.75 & 0.66 & 0.59\\
0.8 & 0.64 & 0.49 & 0.38\\
\bottomrule
\end{tabular}
\end{table}

\subsection{Specifying the design}\label{sec:design}
To use \eqref{eq:n1}, \eqref{eq:nm} or \eqref{eq:ntwo} at the design stage, four
inputs are needed: the covariate distribution, the effect size, the error
distribution, and, for non-iid errors, the scale function.

The purpose of describing the covariate is to
compute the asymptotic variance of the quantile regression estimators when the data
are not yet available. In the planning stage of a study, the covariate mean and
variance from previous similar studies can be used, so that complete historical data
are not required. A binary, normal or uniform distribution is specified by its mean
and standard deviation (or by $p$, or by the limits $a$ and $b$), and the model may
include transformed terms of the covariate, such as $X^2$, $X^3$, $\sqrt X$ or
$\log X$. $D_0$ and $D_1$ are then expectations over this covariate distribution; they
have the closed forms of Section~\ref{sec:D} for a single linear term, and can
otherwise be computed exactly from the moments of $X$ or by Monte Carlo
(Section~\ref{sec:software}).

As in Section~\ref{sec:power}, the effect size $\delta$ is a clinically
meaningful effect at the quantile of interest, chosen either based on previous studies
or clinical background. Because the effect of a covariate can differ between quantiles,
$\delta$ should be stated for each $\tau$ separately, as in Section~\ref{sec:example},
rather than carried over from a mean difference.

The sparsity $s(\tau)$ is specified through a
parametric error distribution with a scale parameter, or estimated from the residuals
of a pilot study, as described in Section~\ref{sec:sparsity}. When published quantiles
are available, a parametric distribution can be fitted to them, as with the
log-normal in Section~\ref{sec:example}.

Under the location--scale model only the relative scale
matters: multiplying $\bgamma$ by a constant and dividing the error scale by the same
constant leaves the model unchanged. We recommend fixing $h(\mu)=1$, that is
$h(X)=1+\gamma_1(X-\mu)$, so that the error distribution describes the spread of the
outcome at the covariate mean, which matters much more than how the spread changes with
$X$ (Section~\ref{sec:hetero}); in our R function \texttt{power.rq.test} this is
\texttt{gamma = c(1 - g1*mu, g1)}. For a binary covariate, $h_1/h_0$ is the ratio of
the spreads in the two groups, which can be estimated from previous studies by the
ratio of the interquartile ranges, or by the ratio of the densities $f_0/f_1$ at the
quantile of interest. For a continuous covariate, $\gamma_1$ is the relative change in
spread per unit of $X$, for example from the interquartile ranges of the
outcome at two covariate values. The scale must be positive over the range of the
covariate (for a normal covariate, a truncated range; Section~\ref{sec:D}).
The effect and the scale are linked: under the model,
$\beta_j(\tau')=\beta_j(\tau)+\gamma_j\{F^{-1}(\tau')-F^{-1}(\tau)\}$, so the effect at the
quantile of interest and $\bgamma$ together fix the effect at every other quantile, and the
planner should check that the implied effects, for example at the median, are plausible.
If no information on the spread is available, the iid model ($\gamma_1=0$) can be used,
with the error spread at the covariate mean, and a few values of $\gamma_1$ examined as a
sensitivity analysis. Section~\ref{sec:software} shows how these inputs are given in our R package to
\texttt{rqfun} and \texttt{power.rq.test}.

As an example with a continuous covariate, suppose the effect of age on a waiting time
is to be tested at $\tau=0.75$, with age approximately $N(60,10^2)$, and a previous study
reports interquartile ranges of the waiting time of 20 days at age 50 and 26 days at age
70. With a normal error and $h(60)=1$, the interquartile range at age 60 is 23 days, so the
error standard deviation at the mean is $\sigma=23/1.349=17.05$ days, and
$h(70)/h(50)=(1+10\gamma_1)/(1-10\gamma_1)=1.3$ gives $\gamma_1=0.0130$ per year. To detect
an increase of $\delta=0.3$ days per year of age in the 75th percentile, which implies an
increase of $0.3-\gamma_1\sigma\times0.674=0.15$ days per year in the median, \eqref{eq:n1}
with the sandwich variance gives $n=465$, and the iid formula with $\sigma=17.05$ gives 473.
In 2000 data sets of size 465 simulated with our R function \texttt{sim.rq.power}, the power of the
heteroscedastic rank-score test was 0.80 (Monte Carlo standard error 0.009), and that of the
\texttt{nid} Wald test 0.80.

\section{Simulation study}\label{sec:sim}
We evaluated the sample size formulas by simulation. In each setting, the sample size
was computed for 80\% power at two-sided $\alpha=0.05$, 5000 data sets of that size
were generated from the assumed model, and quantile regression was fitted with
\texttt{rq} in the {\it quantreg} package. The empirical power is the proportion of
rejections, with Monte Carlo standard error about 0.006 at power 0.8 and 0.003 at
level 0.05. Unless stated otherwise, the Wald test used either the iid standard error
(\texttt{se = "iid"}), which is the assumption of \eqref{eq:iid}, or the
Hendricks--Koenker sandwich standard error (\texttt{se = "nid"}), with critical values
from the $t$ distribution with $(n-q-1)$ degrees of freedom. We also applied the
rank-score test \citep{gutenbrunner1993,koenker1999}, as in \texttt{anova.rq} with
\texttt{test = "rank"}, which compares the fits with and without the tested
coefficient(s) and needs no estimate of the sparsity; we used its iid form under iid
errors and its heteroscedastic form (\texttt{iid = FALSE}) under location--scale errors.
The type I error was estimated at the same sample size with the tested coefficient(s)
set to 0.

\subsection{Homoscedastic errors}\label{sec:homo}
Table~\ref{tab:prelim} gives the results under iid errors for five designs, including
heavy-tailed (Cauchy) and skewed (log-gamma) errors and a test of two coefficients
($X$ and $X^2$, $\beta_1=0.25$, $\beta_2=0.15$, $n=151$ to 177).
With the iid standard error, the empirical power is between 0.76 and 0.80 at the sample
size for 80\% power, so the formula is slightly optimistic, by up to 0.04.
The type I error of this test is somewhat above the nominal level, 0.05 to 0.07, and 0.08 to 0.09
in the two-coefficient design.
With the \texttt{nid} standard error, the
type I error is closer to or below 0.05 (0.03 to 0.06, and 0.06 to 0.07 for the
two-coefficient design), and the power is 0.73 to 0.79, lower for Cauchy errors.
By a normal approximation, the sample size needed for 80\% power with the \texttt{nid}
standard error is 2\% to 17\% (median 10\%) larger than \eqref{eq:n1}, the largest
increases being for Cauchy errors.
Under location--scale errors it is 1\% to 14\% (median 6\%) larger.
This is the basis of the inflation recommended in Section~\ref{sec:recommend}.
Because the type I error of the iid-standard-error test is above the nominal level, its
power is not directly comparable with the target.
With the critical value set to the 95th percentile of the Wald statistic under $H_0$, its size-adjusted power was 0.73 to 0.77 for a single coefficient and 0.65 to 0.70 in the two-coefficient design.
These numbers are below that of the \texttt{nid} test (0.76 to 0.79, and 0.71 to 0.74, respectively).
The powers are 0.66 to 0.79 under location--scale errors, against 0.73 to 0.81 (Section~S2 and Table~S11 of the Supplementary Material).
We therefore do not recommend the iid standard error in the analysis.

The rank-score test was better calibrated than either Wald test
(Table~\ref{tab:prelim}). For the single-coefficient designs its power was 0.76 to 0.82
and its type I error 0.044 to 0.056, so it came within 0.04 of the target power at the
planned sample size without inflation, including for Cauchy and log-gamma errors. In the
two-coefficient design its power was 0.75 to 0.80 and its type I error 0.043 to 0.044.
The rank-score test is also cheap to compute. On one
core of a cloud server, it took 0.2 to 0.5\,ms per data set (Intel Xeon CPU, 2.1 GHz) at these sample sizes
($n=151$ to 1407), against 1.4 to 2.9\,ms for fitting the model and computing the
\texttt{nid} standard errors, which need two further fits to estimate the sparsity.
Confidence intervals by inverting the rank test (\texttt{summary} with
\texttt{se = "rank"}), the default in {\it quantreg} for $n<1001$, took 0.7 to 3.6\,ms for
$n=200$ to 1407, 1.4 to 2.8 times as long as the \texttt{nid} standard errors. Computing time
is therefore not a reason to prefer the Wald test.

\begin{figure}[ht]
\centering
\includegraphics[width=\textwidth]{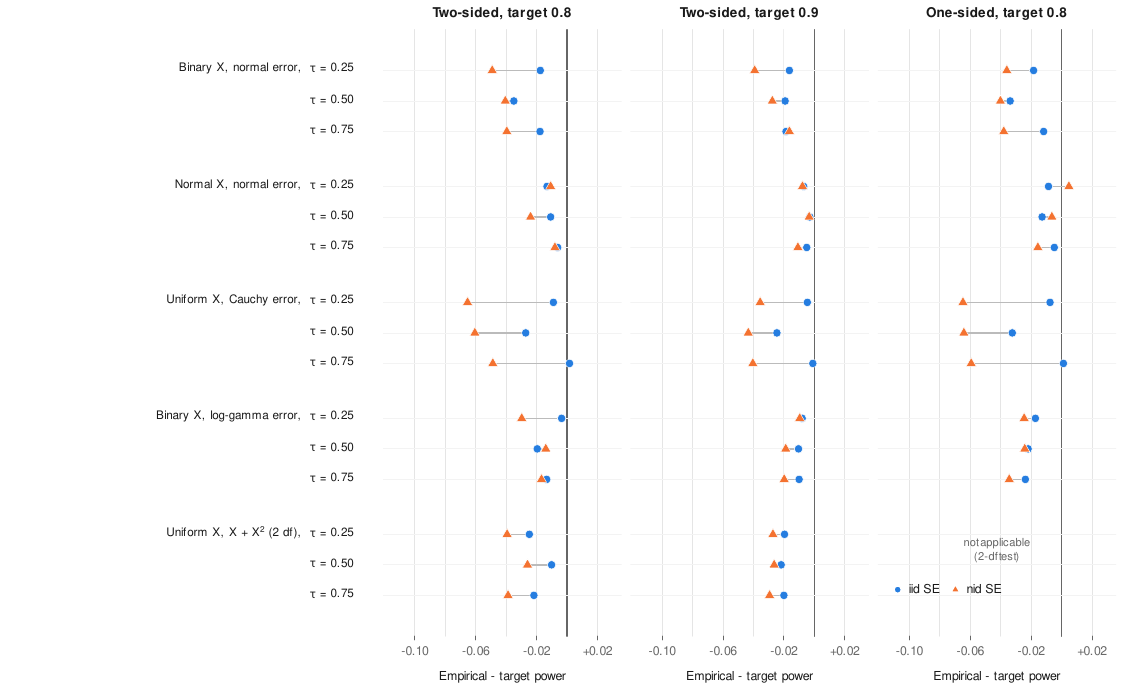}
\caption{Empirical minus target power of the Wald test with iid or \texttt{nid}
standard errors at the sample size from \eqref{eq:n1}, iid errors, 5000 replicates.
Left: two-sided $\alpha=0.05$, target 0.8 (Table~\ref{tab:prelim}); middle: two-sided,
target 0.9; right: one-sided $\alpha=0.05$, target 0.8.}
\label{fig:calib}
\end{figure}

Figure~\ref{fig:calib} shows the same designs with a target power of 0.9 (two-sided)
and with one-sided tests at power 0.8 and level 0.05 (single-coefficient designs only);
the numbers are in Table~S6 of the Supplementary Material. With the iid standard error,
the empirical power was 0.88 to 0.90 for a target of 0.9, and 0.77 to 0.80 for one-sided
tests; with the \texttt{nid} standard error it was 0.86 to 0.90 and 0.74 to 0.80. The
one-sided type I error was 0.046 to 0.066 with the iid and 0.034 to 0.054 with the
\texttt{nid} standard error. The formulas therefore behave in the same way for these
targets as in Table~\ref{tab:prelim}, and the same inflation applies.

\begin{table}[ht]
\centering
\caption{Simulation under iid errors (5000 replicates). Empirical power at the sample
size $n$ that the formula gives for 80\% power, and type I error at the same $n$, of
the Wald test with iid or \texttt{nid} standard errors and of the rank-score test (rank);
two-sided $\alpha=0.05$.}
\label{tab:prelim}
\small
\begin{tabular}{llrcrrrrrr}
\toprule
 & & & & \multicolumn{3}{c}{Power} & \multicolumn{3}{c}{Type I error}\\
\cmidrule(lr){5-7}\cmidrule(lr){8-10}
Design & $\tau$ & $n$ & Formula & iid & nid & rank & iid & nid & rank\\
\midrule
Binary $X$, normal error & 0.25 & 236 & 0.80 & 0.782 & 0.751 & 0.789 & 0.070 & 0.040 & 0.049\\
 & 0.50 & 200 & 0.80 & 0.765 & 0.759 & 0.819 & 0.057 & 0.036 & 0.056\\
 & 0.75 & 236 & 0.80 & 0.782 & 0.760 & 0.794 & 0.067 & 0.039 & 0.044\\
Normal $X$, normal error & 0.25 & 417 & 0.80 & 0.787 & 0.789 & 0.798 & 0.065 & 0.055 & 0.054\\
 & 0.50 & 353 & 0.80 & 0.789 & 0.776 & 0.794 & 0.059 & 0.055 & 0.047\\
 & 0.75 & 417 & 0.80 & 0.794 & 0.792 & 0.795 & 0.062 & 0.050 & 0.048\\
Uniform $X$, Cauchy error & 0.25 & 700 & 0.80 & 0.791 & 0.735 & 0.795 & 0.070 & 0.035 & 0.053\\
 & 0.50 & 235 & 0.80 & 0.773 & 0.739 & 0.759 & 0.065 & 0.037 & 0.047\\
 & 0.75 & 700 & 0.80 & 0.802 & 0.751 & 0.778 & 0.065 & 0.031 & 0.046\\
Binary $X$, log-gamma error & 0.25 & 1407 & 0.80 & 0.796 & 0.770 & 0.808 & 0.055 & 0.048 & 0.053\\
 & 0.50 & 728 & 0.80 & 0.780 & 0.786 & 0.799 & 0.052 & 0.044 & 0.049\\
 & 0.75 & 547 & 0.80 & 0.787 & 0.783 & 0.802 & 0.061 & 0.047 & 0.047\\
Uniform $X$, $X+X^2$ (2 df) & 0.25 & 177 & 0.80 & 0.775 & 0.761 & 0.751 & 0.087 & 0.068 & 0.044\\
 & 0.50 & 151 & 0.80 & 0.790 & 0.774 & 0.777 & 0.077 & 0.057 & 0.044\\
 & 0.75 & 177 & 0.80 & 0.778 & 0.761 & 0.803 & 0.087 & 0.070 & 0.043\\
\bottomrule
\end{tabular}
\end{table}

\subsection{Location--scale errors}\label{sec:ls}
Under the location--scale model $Y=\beta_0+\beta_1X+(1+\gamma_1X)\varepsilon$, we used
binary ($p=0.5$, $\beta_1=0.5$), normal ($N(2,0.5^2)$, $\beta_1=0.8$) and uniform
($U(0,2)$, $\beta_1=0.5$) covariates, normal and log-gamma errors, $\gamma_1=0.25$ and
0.5, and $\tau=0.25$, 0.5, 0.75 and 0.9, 48 settings in all. The sample size was
computed with the sandwich variance \eqref{eq:ls} (\texttt{gamma} in
\texttt{power.rq.test}). Table~S1 of the Supplementary Material gives the results for
all 48 settings.
With the scale written as $1+\gamma_1X$, the error scale at the covariate mean is
$1+\gamma_1\mu$, and the iid formula with this scale gave sample sizes within 5\% of the
sandwich sample size in all 48 settings ($n_{\mathrm{iid}}$ in Table~S1), in line with
Section~\ref{sec:hetero}; with the scale at $X=0$ it gave 1.27 to 3.89 times fewer
subjects. At the sandwich sample size, the empirical power with the
\texttt{nid} standard error was 0.75 to 0.80 in all 48 settings, and its type I error
0.037 to 0.067. The iid standard error, which is not valid under heteroscedasticity,
had type I error up to 0.10. The heteroscedastic rank-score test had power 0.72 to 0.82
and type I error 0.038 to 0.062 (Table~S1), and took 0.4 to 0.8\,ms per data set,
against 1.4 to 2.2\,ms for the \texttt{nid} Wald test. Its power was 0.78 to 0.82 for the
binary covariate, above that of the \texttt{nid} Wald test (0.75 to 0.78), but lower for
the normal covariate at $\tau=0.9$ (0.72 to 0.76).

\subsection{Equal slopes at two quantiles}\label{sec:simtwo}
For the test of Section~\ref{sec:twotau}, Table~\ref{tab:simtwo} gives the results for
binary and uniform covariates, three pairs of quantiles and $\gamma_1=0.25$ and 0.5, with
the Wald test of \texttt{anova} on a fit at both quantiles (\texttt{se = "nid"}). The
empirical power was 0.76 to 0.79, except for the extreme pair (0.1, 0.9) with
$\gamma_1=0.5$, where $n$ is small (about 160) and the power was 0.69 to 0.71. The test
was conservative, with type I error 0.030 to 0.051. The {\it quantreg} package (version
5.97) implements the test of equal slopes across quantiles only as a Wald test, so the
rank-score test was not evaluated for this design.
For the example of Section~\ref{sec:twotau}, the test had power 0.77 at $n=278$, and type
I error 0.041 when $\gamma_1=0$. It is less well calibrated for widely separated quantiles: for $(\tau_1,\tau_2)=(0.1,0.9)$ and a sample size of about 160,
the empirical power was only 0.69 to 0.71
(Table~\ref{tab:simtwo}), because the sparsity at extreme quantiles is estimated poorly
in small samples. For such pairs, or when \eqref{eq:ntwo} gives fewer than about 200
subjects, we recommend increasing the sample size by 20\% or checking it by simulation.

\begin{table}[!htb]
\centering
\caption{Simulation of the test of equal slopes at two quantiles (5000 replicates).
Normal errors, location--scale model with $\bgamma=(1,\gamma_1)\T$; type I error with
$\gamma_1=0$ at the same $n$.}
\label{tab:simtwo}
\small
\begin{tabular}{llrrrrr}
\toprule
Covariate & $(\tau_1,\tau_2)$ & $\gamma_1$ & $\delta$ & $n$ & Power & Type I error\\
\midrule
Binary & (0.25, 0.75) & 0.25 & 0.337 & 876 & 0.792 & 0.051\\
Uniform & (0.25, 0.75) & 0.25 & 0.337 & 792 & 0.784 & 0.049\\
Binary & (0.5, 0.9) & 0.25 & 0.320 & 1201 & 0.779 & 0.043\\
Uniform & (0.5, 0.9) & 0.25 & 0.320 & 1086 & 0.779 & 0.046\\
Binary & (0.1, 0.9) & 0.25 & 0.641 & 509 & 0.759 & 0.039\\
Uniform & (0.1, 0.9) & 0.25 & 0.641 & 461 & 0.770 & 0.044\\
Binary & (0.25, 0.75) & 0.5 & 0.674 & 278 & 0.766 & 0.041\\
Uniform & (0.25, 0.75) & 0.5 & 0.674 & 281 & 0.770 & 0.047\\
Binary & (0.5, 0.9) & 0.5 & 0.641 & 381 & 0.766 & 0.038\\
Uniform & (0.5, 0.9) & 0.5 & 0.641 & 386 & 0.760 & 0.042\\
Binary & (0.1, 0.9) & 0.5 & 1.282 & 162 & 0.690 & 0.030\\
Uniform & (0.1, 0.9) & 0.5 & 1.282 & 164 & 0.710 & 0.035\\
\bottomrule
\end{tabular}
\end{table}

\subsection{Sparsity estimated from a pilot study}\label{sec:pilot}
To study the kernel option, we drew 1000 pilot samples of $r=50$, 100 or 200 errors from
normal, Cauchy and log-gamma distributions, and computed the sample size from each pilot
for a binary covariate ($p=0.5$, $\beta_1=0.5$).
We then evaluated the power actually
achieved at that sample size under the true error distribution. Tables~S2 and S3 of
the Supplementary Material compare the bandwidth $1.5\,\hat\sigma\,r^{-1/5}$ used in \citet{gong2016} with
Silverman's rule, with the normal and the cubic kernel. With the normal kernel, the
former bandwidth over-smooths: it
overestimates the sample size by 14\% to 116\% for normal and log-gamma errors, which is
conservative (achieved power 0.84 to 0.97), and it fails for Cauchy errors at the median,
where the standard deviation of the residuals is unstable and the sample size is
overestimated more than tenfold. Silverman's rule, which uses the interquartile range,
gives a median sample size within about 15\% of the true one at $\tau=0.5$ for normal and
log-gamma errors and 36\% to 63\% above it for Cauchy errors, with achieved power 0.82
to 0.91. At $\tau=0.9$ both rules are less reliable: with Silverman's rule the achieved
power was below 0.7 in 21\% to 32\% of pilots for normal errors.
The Cauchy upper tail could not be estimated reliably from any pilot size studied.
The cubic kernel behaved similarly to the normal
kernel with a smaller bandwidth (Table~S3).
We recommend Silverman's bandwidth for a pilot of at least 100 subjects
(default bandwidth in our {\it power.ctepd} package).
For upper quantiles, we recommend a sample size based on a conservative (larger) estimate of the sparsity.

Table~S10 of the Supplementary Material compares, in the same design, the kernel estimate
(normal kernel, Silverman's rule) with the difference-quotient estimate, each as a point
estimate and as the bootstrap upper 80\% confidence limit (200 resamples of the pilot
residuals). At the median the two point estimates behaved alike, and the upper limit
reduced the proportion of pilots with achieved power below 0.7 from 4\% to 15\% to at most
2\%, at the cost of a median sample size 25\% to 50\% above the true one for normal and
log-gamma errors. At $\tau=0.9$ with normal errors, the kernel upper limit gave achieved
power below 0.7 in 16\%, 9\% and 6\% of pilots of size 50, 100 and 200, against 33\%, 26\%
and 20\% for the point estimate.
With the kernel upper limit, the median sample size was 15\% to 20\% above the true one;
the difference quotient was more variable and more conservative (median sample size 1.5 to
1.7 times the true one with the upper limit). For Cauchy errors at $\tau=0.9$, the kernel
estimate underestimated the sample size and the difference quotient overestimated it two-
to sixfold.
The far tail of a very heavy-tailed error cannot be planned from a pilot of
this size. We therefore recommend the kernel estimate with Silverman's bandwidth, planned
with its bootstrap upper 80\% limit (\texttt{conf = 0.8} in \texttt{power.rq.test}), from a
pilot of at least 100.

\subsection{Comparison with existing approaches}\label{sec:compare}
In practice, the sample size of a quantile regression study is often chosen by one of
three shortcuts: the iid formula \eqref{eq:iid}, as in \citet{yanuar2018}; the least
squares formula with the quantile effect $\delta$ in place of the mean effect; or the
least squares sample size multiplied by $\pi/2$, the asymptotic relative efficiency of
the median under normality. We compared these with our formula in 24 settings: binary
($p=0.5$) and uniform ($U(0,2)$) covariates with $\beta_1=0.5$; normal, $t_3$ and
log-gamma iid errors and normal location--scale errors with $\bgamma=(1,0.5)\T$; and
$\tau=0.5$, 0.75 and 0.9. As a benchmark, we found the sample size at which the Wald
test with \texttt{nid} standard errors has empirical power 0.8, by simulating 2000 data
sets at four sample sizes and interpolating. For least squares, the error variance was
the marginal variance of the error, and for the iid formula under location--scale errors
the error scale at the covariate mean (Section~\ref{sec:hetero}). Figure~\ref{fig:compare} shows the results for the
binary covariate, and Table~S5 of the Supplementary Material gives them for both covariates.

Our formula was 4\% to 16\% below the benchmark in 22 of the 24 settings, and 26\% to
29\% below it for $t_3$ errors at $\tau=0.9$. Table~\ref{tab:inflate} gives the
corresponding inflation needed for the \texttt{nid} Wald test, which is the basis of the
recommendation in Section~\ref{sec:recommend}. The iid formula coincides with ours under iid
errors. Under location--scale errors, with the error scale at the covariate mean, it was 1\%
to 4\% below the benchmark for the uniform covariate and 10\% to 12\% below it for the
binary covariate, against 4\% to 8\% for our formula, so the heteroscedasticity added
little once the spread was specified at the centre of the covariate distribution. The least
squares formula was 41\% to 70\% below the
benchmark for normal errors, because it ignores the lower efficiency of quantile
regression, but 46\% above it for $t_3$ errors at the median. The $\pi/2$ rule was close to
the benchmark only at the median under normal errors; at $\tau=0.9$ it gave about half the
required sample size for normal, $t_3$ and location--scale errors but 30\% too many for
log-gamma errors, and for $t_3$ errors at the median it gave more than twice the required
sample size. Shortcuts based on least squares can therefore err in either direction, by
a factor of two or more, and the sparsity at the quantile of interest and the spread of
the errors at the centre of the covariate distribution should be taken into account
explicitly.

\begin{table}[ht]
\centering
\caption{Inflation (\%) of the sample size from \eqref{eq:n1} needed for 80\% power with
the Wald test with \texttt{nid} standard errors: $100(n_{\mathrm{b}}/n-1)$, where
$n_{\mathrm{b}}$ is the benchmark of Section~\ref{sec:compare} (Table~S5), for a binary /
uniform covariate. The benchmark has a Monte Carlo error of a few per cent.}
\label{tab:inflate}
\begin{tabular}{lccc}
\toprule
Error & $\tau=0.5$ & $\tau=0.75$ & $\tau=0.9$\\
\midrule
Normal & 10 / 7 & 11 / 7 & 11 / 12\\
$t_3$ & 9 / 8 & 18 / 17 & 35 / 41\\
Log-gamma & 9 / 7 & 11 / 8 & 14 / 14\\
Normal, location--scale & 9 / 4 & 7 / 5 & 9 / 8\\
\bottomrule
\end{tabular}
\end{table}

\begin{figure}[ht]
\centering
\includegraphics[width=\textwidth]{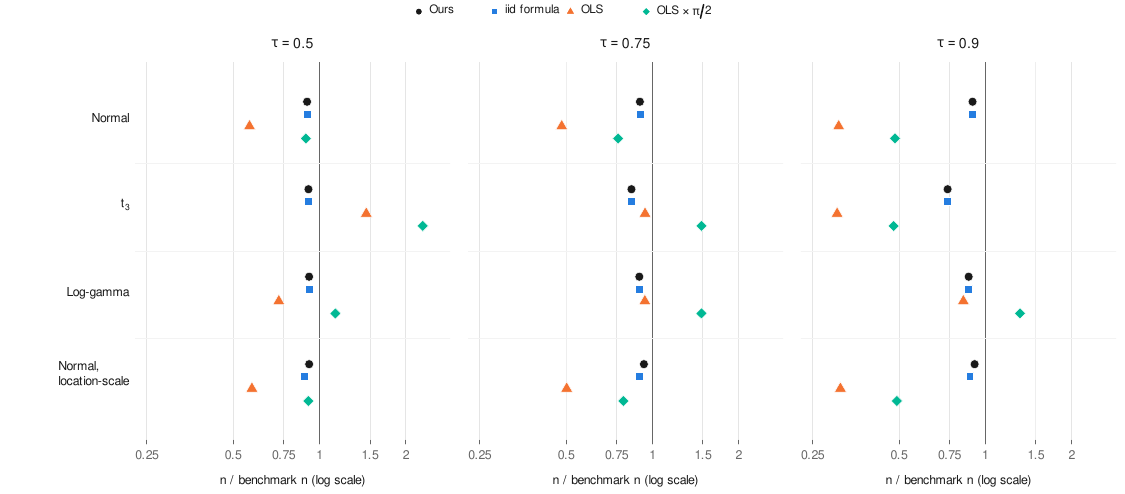}
\caption{Sample size for 80\% power by different methods, relative to the benchmark
(log scale); binary covariate ($p=0.5$, $\beta_1=0.5$), two-sided $\alpha=0.05$.
Benchmark: $n$ at which the Wald test with \texttt{nid} standard errors has empirical
power 0.8 (2000 replicates per point). Ours: \eqref{eq:n1} with \eqref{eq:iid} or
\eqref{eq:ls}; iid formula: \eqref{eq:iid} for all errors, as in \citet{yanuar2018}, with
the error scale at the covariate mean for location--scale errors; OLS:
least squares formula with the quantile effect; OLS$\times\pi/2$: the median efficiency
rule. Values to the left of 1 give an underpowered study. The sample sizes are in
Table~S5 of the Supplementary Material.}
\label{fig:compare}
\end{figure}

\subsection{Robustness to misspecified design inputs}\label{sec:misspec}
In the simulations above the data were generated from the model used for planning. At the
design stage, however, the error distribution and the scale are only guesses. To study the
effect of wrong inputs, we planned the sample size with \texttt{power.rq.test} under one
model and generated data from another with the same $\tau$-th quantile line, for binary
($p=0.5$) and $U(0,2)$ covariates, $\beta_1=0.5$ and $\tau=0.5$, 0.75 and 0.9 (63
settings, 5000 replicates each).
We considered four kinds of error:
1) A normal error assumed when the truth was $t_3$ or log-exponential with the same interquartile range.
2) A wrong scale, with $\gamma_1$ half the true value of 0.5 or 1, iid errors assumed when $\gamma_1\neq0$, or $\gamma_1=0.5$ assumed when the errors were iid.
3) A nonlinear true
scale, $h(X)=\exp(0.7(X-1))$ or $0.5+0.5X^2$, planned with its least squares line.
4) For the binary covariate, normal errors assumed when the error was normal in one group and
skewed in the other. Tables~S8 and S9 of the Supplementary Material give the results.

The sample size is most sensitive to the tail of the error distribution and to the scale.
A normal error assumed for $t_3$ errors with the same interquartile range gave about the right sample size at the median (power 0.81 to 0.84 with the rank-score test) but 15\% too few subjects at $\tau=0.75$ (power 0.70) and less than half the required number at $\tau=0.9$ (power 0.44).
For the skewed error the same assumption gave 1.6 to 2.4 times the required number at the upper quantiles, and a study with power 0.94 to 0.99.
Under heteroscedastic errors, iid errors with the error scale at $X=0$ gave 27\% to 62\% of
the required sample size and power 0.30 to 0.64.
However, iid errors with the scale at the covariate mean gave 90\% to 106\% of the required sample size and power 0.78 to 0.83, so the spread at the centre
of the covariate distribution matters much more than how it changes with $X$
(Section~\ref{sec:hetero}).
Halving $\gamma_1$ gave power 0.57 to 0.72.
A nonlinear scale planned with its least squares line gave 76\% to 89\% of the required sample size and power 0.68 to 0.78.
It also inflated the type I error of both tests to 0.06 to 0.08.
A skewed error in one group was conservative.
In all settings with a linear scale, the rank-score test kept its type I error between 0.04 and 0.07,
and it was at least as powerful as the \texttt{nid} Wald test in all but the nonlinear-scale
settings.

For planning, these results suggest three precautions: 1) Specify the error distribution in
the tail at the quantile of interest, for example from published quantiles or pilot
residuals, rather than from its central spread. 2) Specify the spread of the outcome at the
centre of the covariate distribution. 3) Report the sample size for a range of plausible
tail shapes and values of $\gamma_1$.

\subsection{Recommendations for the analysis}\label{sec:recommend}
The formulas of Section~\ref{sec:power} give the power of a Wald test that uses the true
asymptotic variance, whereas in the analysis the variance is estimated. The
iid standard error (\texttt{se = "iid"}) matches \eqref{eq:iid} but is not valid under
heteroscedasticity, and in our simulations its type I error was 0.05 to 0.07 even under
iid errors. We therefore recommend planning for the analysis with the rank-score test
\citep{gutenbrunner1993,koenker1999}, in its heteroscedastic form (\texttt{iid = FALSE})
when the spread of the outcome may depend on the covariates. It needs no estimate of the
sparsity, has the same local power as the Wald test, so that \eqref{eq:n1} applies to it,
and in our simulations of a single coefficient it reached power within 0.04 of the target
at the sample size from \eqref{eq:n1} in 58 of 60 settings, with type I error close to 0.05
(Sections~\ref{sec:homo}--\ref{sec:ls}); no inflation is needed. The exceptions were a
normal covariate at $\tau=0.9$ with log-gamma location--scale errors (power 0.72 and 0.74;
Table~S1), where a check by simulation is advisable.
If a Wald test is preferred, for example because confidence intervals from standard errors are wanted, it should use the Hendricks--Koenker sandwich standard error (\texttt{se = "nid"}; \citealp{hendricks1992},
with the bandwidth of \citealp{hall1988}).
This choice is valid under both models and kept the type I error closer to 0.05 (0.031 to 0.055 under iid errors and 0.037 to 0.067 under location--scale errors for a single coefficient, and 0.057 to 0.070 for a two-coefficient
test).
Because this test is less powerful than the formula predicts, the sample size from
\eqref{eq:n1} should then be increased, by about 10\% for light-tailed or skewed errors up
to $\tau=0.75$ and 15\% at $\tau=0.9$, and for heavy-tailed errors by about 20\% at
$\tau=0.75$ and 40\% at $\tau=0.9$ (Table~\ref{tab:inflate}). Table~\ref{tab:inflate} has no
row for Cauchy errors; with them the \texttt{nid} power was 0.74 to 0.75 at every quantile,
including the median (Table~\ref{tab:prelim}), which corresponds to 13\% to 17\% more
subjects, so for very heavy tails about 20\% is advisable at the median as well. The formula then gives a
starting value, which can be checked by simulation with \texttt{sim.rq.power}
(Section~\ref{sec:software}). For a test of two coefficients the
same applies: the rank-score test came within 0.05 of the target power at the sample
size from \eqref{eq:nm}, and the \texttt{nid} Wald test needed about 10\% more.
When the planned sample size is small, it should be checked by simulation;
for the test of equal slopes at two quantiles only the Wald test is available
(Section~\ref{sec:simtwo}).

\section{Application}\label{sec:example}

\citet{jiang2018} studied whether being diagnosed at a dedicated breast assessment
unit (DAU) is associated with a shorter diagnostic interval, the time from a
patient's first referral or test to the cancer diagnosis, for symptomatic breast
cancer patients in Ontario. Using the Ontario Cancer Registry linked to
administrative healthcare data, 47\% of patients were diagnosed in a DAU and 53\%
in usual care. Multivariable quantile regression, adjusted for possible
confounders, estimated a 10-day (95\% CI 7.8 to 11.9) reduction in the median
diagnostic interval for DAU patients, and reductions of 19 days at the 75th
percentile and 22 days at the 90th percentile. The diagnostic interval is
right-skewed, and the effect of a DAU grows towards the upper tail, which is the
setting where quantile regression answers the
clinical question, and where the location--scale model of
Section~\ref{sec:asym} applies.

Suppose a new study is planned to confirm the effect of a DAU on the diagnostic
interval, for example in another province or health region. The covariate of
interest is binary, $X=1$ for diagnosis in a DAU, with $P(X=1)=p=0.47$ as in
\citet{jiang2018} (2045 of 4381 patients diagnosed in 2011). The effects to detect
are the adjusted reductions of $\delta=9.9$, 19.2 and 21.8 days at $\tau=0.5$, 0.75
and 0.9, with a two-sided test at $\alpha=0.05$ and 80\% power.
With a binary covariate, $D_0$ and $D_1$ in \eqref{eq:iid} and \eqref{eq:ls} have
closed forms, and the asymptotic variance of the slope under the location--scale
model, $V_{11}$ in the notation of Section~\ref{sec:onetau}, is
\begin{equation}\label{eq:binvar}
V_{11}=\tau(1-\tau)\left\{\frac{1}{(1-p)f_0^2}+\frac{1}{p\,f_1^2}\right\},
\end{equation}
where $f_0$ and $f_1$ are the densities of the diagnostic interval at its $\tau$-th
quantile in the usual care and DAU groups. Under iid errors the two densities are
equal, and \eqref{eq:binvar} reduces to $\tau(1-\tau)/\{f^2p(1-p)\}$.

The remaining inputs are the densities. \citet{jiang2018} report the 50th, 75th and
90th percentiles of the diagnostic interval in each group: 40, 78 and 135 days in
usual care and 28, 54 and 106 days in a DAU. A log-normal distribution fitted to
these three quantiles, by regressing the log quantiles on the standard normal quantiles
through the log median, has median 40 days and $\sigma=0.958$ in usual care, and median
28 days and $\sigma=1.025$ in a DAU. The two scale parameters are close, so a DAU acts
roughly multiplicatively on the diagnostic interval: on the original scale both the
location and the spread are smaller, which is the location--scale model rather than
the iid model. The densities of the fitted log-normals at each quantile give $f_0$
and $f_1$. For the iid variance we use the density of the pooled outcome, the mixture of the
two groups, at its $\tau$-th quantile, which is what a planner would estimate from pooled
residuals. The published quantiles are not adjusted for confounders.
If the confounders explain part of that spread, the sample sizes below are conservative.

Table~\ref{tab:jiang} gives the sample sizes from \eqref{eq:n1}. Under the
location--scale variance \eqref{eq:binvar}, 569 patients are needed to detect the
10-day reduction in the median and 675 for the 19-day reduction at the 75th
percentile. At the 90th percentile the density is small (the upper tail of the
diagnostic interval is long), and 2726 patients are needed even though the effect is
the largest. The iid variance with the pooled density gives sample sizes 3\% to 4\%
larger. This confirms again that with nearly equal allocation, the
heteroscedasticity matters little. To check the sample sizes, we
simulated 5000 data sets of the location--scale sample size from the fitted
log-normal in each group, shifting the DAU group so that its $\tau$-th quantile is
$\delta$ below that of usual care, and fitted quantile regression with the
\texttt{nid} standard errors of \citet{koenker2005}. The simulated power was 0.765,
0.763 and 0.768, slightly below the nominal 0.8, which is in line with the results
for the \texttt{nid} standard error in Section~\ref{sec:sim}. Because the data were
generated from the same densities as were used to plan, this checks the asymptotic
approximation and the finite-sample behaviour of the test, not the planning inputs.
With the rank-score test recommended in Section~\ref{sec:recommend} (heteroscedastic form),
the simulated power at the location--scale sample sizes of Table~\ref{tab:jiang} was
0.81, 0.79 and 0.79, so no inflation is needed. If the analysis is to use the Wald test
with \texttt{nid} standard errors, we would plan to recruit about 10\% more patients,
626, 743 and 2999 at $\tau=0.5$, 0.75 and 0.9; at these sample sizes the simulated power
was 0.81, 0.80 and 0.81. A study powered for
the 90th percentile needs about 3000 patients, which is feasible with registry data
but not in a typical prospective study, so the median or the 75th percentile is the
more practical primary endpoint.

\begin{table}[ht]
\centering
\caption{Sample size to detect the effect of a DAU on the diagnostic interval
(two-sided $\alpha=0.05$, power 0.8), based on \citet{jiang2018}. $f_0$, $f_1$:
densities at the $\tau$-th quantile in usual care and DAU from the fitted
log-normals; $n$ (iid): iid formula with the density of the pooled outcome; simulated
power of the \texttt{nid} Wald test from 5000 data sets at the location--scale $n$.}
\label{tab:jiang}
\begin{tabular}{rrrrrrr}
\toprule
$\tau$ & $\delta$ (days) & $f_0$ & $f_1$ & $n$ (location--scale) & $n$ (iid) & Simulated power\\
\midrule
0.50 & 9.9 & 0.0104 & 0.0139 & 569 & 585 & 0.765\\
0.75 & 19.2 & 0.00435 & 0.00555 & 675 & 704 & 0.763\\
0.90 & 21.8 & 0.00134 & 0.00165 & 2726 & 2819 & 0.768\\
\bottomrule
\end{tabular}
\end{table}

The effects above are adjusted for confounders in \citet{jiang2018}, but the sample
sizes in Table~\ref{tab:jiang} are for a model with the DAU indicator only. If the
planned analysis also adjusts for a confounder $Z$, such as age, that is correlated
with $X$, the coefficient of $X$ is estimated less precisely. For the model
$Q_{Y}(\tau\mid x,z)=\beta_0+\beta_1x+\beta_2z$ under iid errors, the $(1,1)$ element
of $D_0^{-1}$ is $1/\{p(1-p)(1-\rho^2)\}$, where $\rho$ is the correlation between $X$
and $Z$, so the sample size is inflated by the variance inflation factor
$1/(1-\rho^2)$, as in linear regression. The effect of $Z$ itself does not change the
sample size. Under the location--scale model we computed $D_0$ and $D_1$ for the
design $(1,X,Z)$, with $Z$ standard normal and $\mathrm{corr}(X,Z)=\rho$, and the
densities $f_0$ and $f_1$ as before. Table~\ref{tab:jiangsens} gives the sample sizes
for a moderate correlation, $\rho=0.3$ and $\rho=0.5$. A correlation of 0.3 increases
the sample size by about 10\% (623, 740 and 2993 at $\tau=0.5$, 0.75 and 0.9), and a
correlation of 0.5 by about 33\% (754, 897 and 3631), close to the factors
$1/(1-0.3^2)=1.10$ and $1/(1-0.5^2)=1.33$. In the simulation, $Z$ had an effect of 5
days per standard deviation at every quantile, and the model with $X$ and $Z$ was
fitted; the simulated power was between 0.77 and 0.79. A wider simulation check of the
adjustment, with normal and log-gamma errors, is in Section~S4 of the Supplementary
Material. When confounders are expected
in the analysis, this adjustment is made by the argument \texttt{rho} of
\texttt{power.rq.test}, which divides the sample size for $X$ alone by $1-\rho^2$;
with several confounders, $\rho^2$ can be taken as the $R^2$ from regressing $X$ on
them in previous studies. For example, under iid normal errors with standard
deviation 1, \texttt{power.rq.test} gives $n=200$ to detect $\delta=0.5$ at the
median with $P(X=1)=0.47$, and $n=220$ with \texttt{rho = 0.3}:
\begin{verbatim}
x <- rqfun(mu = 0.47, dist = "bin", pos = 2, term = c("1"))
power.rq.test(x = x, power = 0.8, tau = 0.5, beta = c(0, 0.5), sd = 1)
power.rq.test(x = x, power = 0.8, tau = 0.5, beta = c(0, 0.5), sd = 1, rho = 0.3)
\end{verbatim}

\begin{table}[ht]
\centering
\caption{Sensitivity of the sample size in Table~\ref{tab:jiang} to adjustment for a
confounder $Z$ with correlation $\rho$ with the DAU indicator ($\rho=0$: DAU only).
Simulated power from 5000 data sets at the location--scale $n$.}
\label{tab:jiangsens}
\begin{tabular}{rrrrrr}
\toprule
$\rho$ & $\tau$ & $\delta$ (days) & $n$ (location--scale) & $n$ (iid) & Simulated power\\
\midrule
0 & 0.50 & 9.9 & 569 & 585 & 0.765\\
  & 0.75 & 19.2 & 675 & 704 & 0.763\\
  & 0.90 & 21.8 & 2726 & 2819 & 0.768\\
0.3 & 0.50 & 9.9 & 623 & 643 & 0.785\\
  & 0.75 & 19.2 & 740 & 774 & 0.773\\
  & 0.90 & 21.8 & 2993 & 3098 & 0.781\\
0.5 & 0.50 & 9.9 & 754 & 780 & 0.789\\
  & 0.75 & 19.2 & 897 & 939 & 0.780\\
  & 0.90 & 21.8 & 3631 & 3759 & 0.783\\
\bottomrule
\end{tabular}
\end{table}

\section{Software}\label{sec:software}

The methods are implemented in the R package {\it power.ctepd} \citep{powerctepd}.
Similar to the built-in function \texttt{power.t.test} in R, the main function
\texttt{power.rq.test} returns an object of class \texttt{power.htest}: if power
is given, it computes the sample size, and if the sample size \texttt{n} is given,
it computes the power. To use \texttt{power.rq.test}, an \texttt{rqfun} object
needs to be constructed first. The purpose of constructing an \texttt{rqfun}
object is to provide a summary of the covariate (mean, standard deviation and distribution) when the data are not yet available.

In \texttt{power.rq.test}, \texttt{tau} is the quantile of interest, and \texttt{beta}
holds the quantile regression coefficients, the intercept first, of which those in
\texttt{pos} are tested. The parameter \texttt{sd} is the standard deviation, or scale,
of the error distribution and \texttt{dist} is the error distribution: normal
(\texttt{"norm"}), Cauchy (\texttt{"cauchy"}), a gamma error on the log scale
(\texttt{"gamma"}), or a numeric vector of pilot residuals, from which the sparsity is
estimated by kernel smoothing or by the difference quotient (argument \texttt{sparsity}),
optionally as a bootstrap upper confidence limit (argument \texttt{conf}).
For location--scale errors \eqref{eq:ls}, the
coefficients $\bgamma$ of the scale function $h(\bX)=\bX\T\bgamma$ are given in
\texttt{gamma}, one for the intercept and one for each covariate term, and \texttt{rho}
adjusts for correlated confounders (Section~\ref{sec:example}). The companion function
\texttt{sim.rq.power} estimates the power by Monte Carlo simulation from the same
inputs, fitting each data set by \texttt{rq} in the {\it quantreg} package \citep{koenker2005},
with the test chosen by \texttt{se}: a Wald test with \texttt{"iid"} or \texttt{"nid"}, or the rank-score test (\texttt{se = "rank"}).

The following example plans a study with a binary covariate, such as treatment
assignment with equal allocation, to detect a difference of 0.5 in the median
when the error is normal with standard deviation 3:
\begin{verbatim}
library(power.ctepd)
x  <- rqfun(mu = 0.5, dist = "bin", term = "1", pos = 2, method = "exact")
pw <- power.rq.test(x = x, power = 0.8, tau = 0.5, beta = c(0, 0.5),
                    sd = 3, dist = "norm")
pw$n          # 1778
set.seed(2016)
sim.rq.power(n = pw$n, x = x, tau = 0.5, beta = c(0, 0.5), sd = 3,
             dist = "norm", nsim = 1000)$power   # 0.783 (MC SE 0.013)
\end{verbatim}
The required total sample size is 1778, and the simulated power at that size is
0.783, close to the target of 0.8. For comparison, \texttt{power.t.test} with the
same difference and standard deviation gives 566.1 subjects per group, or 1132 in
total before rounding up; the ratio $1778/1132\approx\pi/2$ is the asymptotic relative efficiency of
the median to the mean under normality, as in \eqref{eq:are}.
For users who are not familiar with R, the package also includes a webpage-based
calculator built with Shiny (\url{https://statapps-qreg-samplesize.share.connect.posit.cloud/}). How the design matrices
are computed, and the calculator, are described in Section~S1 of the Supplementary
Material.

\section{Discussion}\label{sec:discussion}

We have presented power and sample size formulas for quantile regression that cover
tests of one or several coefficients at a given quantile and of equal slopes at two
quantiles, under iid errors and under a location--scale model. The sample size depends
on three ingredients: the effect at the quantile of interest, the covariate design
through $D_0$ and $D_1$, and the sparsity $s(\tau)$ of the error. The last of these has
no counterpart in least squares, and it explains why quantile regression may need
several times as many subjects as least squares in the tails of a normal distribution,
but fewer at the median for heavy-tailed errors (Figure~\ref{fig:are}).

The formulas are asymptotic and, in our simulations, slightly optimistic for the Wald test,
whose power at the planned sample size was 0.73 to 0.80 with sandwich (\texttt{nid})
standard errors; the shortfall was largest for heavy-tailed errors and extreme quantiles.
The iid standard error had type I error above the nominal level and, at the same level,
less power. The rank-score test \citep{gutenbrunner1993,koenker1999} has the same local
power as the Wald test but needs no estimate of the sparsity, and it reached power within
0.04 of the target in 58 of 60 single-coefficient settings, with type I error close to 0.05. We therefore
recommend it for the analysis, with the sample size from \eqref{eq:n1} as it stands; with a
Wald test, the sample size should be increased as in Table~\ref{tab:inflate}. A study
planned for another test, such as one based on resampling \citep{kocherginsky2005}, or with
a small planned sample, should be checked by simulation, for example with
\texttt{sim.rq.power}. Shortcuts such as the least squares sample size, with or without the
factor $\pi/2$, were wrong by a factor of two or more in some of our simulations,
and we do not recommend them. A further source of optimism is
that the sparsity is rarely known. When it is estimated from a pilot study, the bandwidth of the
kernel estimate is critical, and planning with the bootstrap upper 80\% limit of the
sparsity protected against an underpowered study at a moderate cost in sample size.

Heteroscedasticity matters less than it may seem. Once the spread of the errors is
specified at the centre of the covariate distribution, the iid formula came within 5\% of
the location--scale sample size in all our settings with a continuous covariate.
It did so also for a binary covariate with equal allocation when the two spreads differ by no more than 1.5-fold
($R=1.04$, against 1.11 and 1.25 for ratios of 2 and 3).
What matters much more is the error spread
itself and the sparsity at the quantile of interest.
This is also confirmed in the misspecification study (Section~\ref{sec:misspec}).
The location--scale formula is needed mainly for a
binary covariate with unequal allocation and unequal spreads, where the iid formula can be
wrong by a factor of two or more in either direction, and for a continuous covariate whose
spread nearly vanishes at one end of its range.

Our results have limitations. The model is linear in the covariates at each quantile,
and the location--scale model is one particular way in which effects can vary across
quantiles; for other forms, the general sandwich \eqref{eq:noniid} requires the
conditional densities, which are rarely available at the design stage. The equal-slopes
test relies on the location--scale model for its covariance, and had lower power than
planned for extreme pairs of quantiles. The adjustment for confounders through
$1/(1-\rho^2)$ is exact under iid errors and approximate otherwise. We have not
considered censored outcomes, for which power methods for quantiles exist in the
two-sample case \citep{farah2026}, nor clustered or longitudinal data. Extending the
formulas to joint tests over several quantiles, to censored quantile regression and to
correlated data are natural directions for future work.

\appendix
\section{Appendix: Derivations}\label{sec:appendix}

\subsection{Moments and slope variance for a single covariate}
With $\bX=(1,X)\T$ and $h(X)=\gamma_0+\gamma_1X$, write
$\psi_k=\E(X^k/h(X))$. Since $\gamma_1X=h(X)-\gamma_0$,
\[
  \gamma_1\psi_{k+1}=\E\left(\frac{X^k\{h(X)-\gamma_0\}}{h(X)}\right)
  =\E(X^k)-\gamma_0\psi_k,
\]
which for $k=0,1$ gives \eqref{eq:mrec}. For the $2\times2$ matrix $D_1$,
$D_1^{-1}=(\psi_0\psi_2-\psi_1^2)^{-1}\begin{pmatrix}\psi_2&-\psi_1\\-\psi_1&\psi_0\end{pmatrix}$,
so the row of $D_1^{-1}$ for the slope is $\bm u\T=(-\psi_1,\psi_0)/(\psi_0\psi_2-\psi_1^2)$ and
\[
  \left(D_1^{-1}D_0D_1^{-1}\right)_{11}=\bm u\T D_0\bm u
  =\frac{\psi_1^2-2\mu\psi_0\psi_1+(\mu^2+\sigma_X^2)\psi_0^2}{(\psi_0\psi_2-\psi_1^2)^2}
  =\frac{(\psi_1-\mu\psi_0)^2+\sigma_X^2\psi_0^2}{(\psi_0\psi_2-\psi_1^2)^2},
\]
which is \eqref{eq:V22}. Under iid errors, $h\equiv1$, $\psi_k=\E(X^k)$,
$\psi_1=\mu\psi_0$ and $\psi_0\psi_2-\psi_1^2=\sigma_X^2$, so \eqref{eq:V22} is
$1/\sigma_X^2$.

For a binary covariate, with $P(X=1)=p$, $\mu=p$, $\sigma_X^2=p(1-p)$,
$\psi_0=(1-p)/h_0+p/h_1$ and $\psi_1=\psi_2=p/h_1$. Then
$\psi_0\psi_2-\psi_1^2=p(1-p)/(h_0h_1)$ and $\psi_1-\mu\psi_0=p(1-p)(1/h_1-1/h_0)$, so
\eqref{eq:V22} becomes
\begin{align*}
  (h_1-h_0)^2+\frac{\{(1-p)h_1+ph_0\}^2}{p(1-p)}
  &=\frac{p(1-p)(h_1-h_0)^2+\{(1-p)h_1+ph_0\}^2}{p(1-p)}\\
  &=\frac{(1-p)h_1^2+ph_0^2}{p(1-p)}
  =\frac{h_0^2}{1-p}+\frac{h_1^2}{p}.
\end{align*}
This is also the asymptotic variance of the difference of the sample $\tau$-th
quantiles of two independent groups of sizes $n(1-p)$ and $np$, in units of
$\tau(1-\tau)s(\tau)^2$, since the density of group $g$ at its quantile is
$1/\{s(\tau)h_g\}$.

\subsection{Covariance between two quantiles}
For $\tau_1<\tau_2$, the Bahadur representation \citep{koenker2005}
\[
  \sqrt n\{\hat\bbeta(\tau_k)-\bbeta(\tau_k)\}=H(\tau_k)^{-1}n^{-1/2}\sum_i\bx_i
  \{\tau_k-I(y_i<\bx_i\T\bbeta(\tau_k))\}+o_p(1)
\]
gives the covariance $\{\min(\tau_k,\tau_l)-\tau_k\tau_l\}H(\tau_k)^{-1}D_0H(\tau_l)^{-1}$,
because
\[
  \mathrm{Cov}(I(y_i<\xi_i(\tau_k)),I(y_i<\xi_i(\tau_l))\mid\bx_i)=\min(\tau_k,\tau_l)-\tau_k\tau_l .
\]
Under the location--scale model, $f_i(\xi_i(\tau_k))=1/\{s(\tau_k)h(\bx_i)\}$, so
$H(\tau_k)=D_1/s(\tau_k)$ and the covariance is
$\{\min(\tau_k,\tau_l)-\tau_k\tau_l\}s(\tau_k)s(\tau_l)D_1^{-1}D_0D_1^{-1}$. The variance of
$\sqrt n\{\hat\beta_j(\tau_2)-\hat\beta_j(\tau_1)\}$ is therefore
\[
  \Sigma_{jj}\{\tau_1(1-\tau_1)s(\tau_1)^2+\tau_2(1-\tau_2)s(\tau_2)^2
  -2\tau_1(1-\tau_2)s(\tau_1)s(\tau_2)\}=\Sigma_{jj}\omega^2,
\]
as in Section~\ref{sec:twotau}.
Under iid errors the same argument holds with $D_1=D_0$, but then all slopes are equal
and $\delta=0$.

\subsection{Variance inflation for a correlated confounder}
Under iid errors, the variance of the coefficient of $X$ in the model with covariates
$(1,X,\bm Z)$ is $\tau(1-\tau)s(\tau)^2$ times the corresponding diagonal element of
$\{\E(\bX\bX\T)\}^{-1}$. By the formula for the inverse of a partitioned matrix, this
element is $1/\E((X-\alpha_0-\bm\alpha\T\bm Z)^2)$, where $\alpha_0+\bm\alpha\T\bm Z$
is the best linear predictor of $X$ from $\bm Z$. The residual variance is
$\sigma_X^2(1-\rho^2)$, where $\rho^2$ is the squared multiple correlation of $X$ with
$\bm Z$, so the variance, and the sample size, are $1/(1-\rho^2)$ times those for the
model without $\bm Z$. The coefficients of $\bm Z$ do not enter. Under location--scale
errors the factor is approximate.

\section*{Acknowledgements}
This research is supported in part by a Natural Sciences and Engineering Research
Council of Canada (NSERC) grant to the second author.

\section*{Data availability}
The illustrative example uses only published summary statistics, the group quantiles and
adjusted effects reported by \citet{jiang2018}; no individual patient data were used. The
methods are implemented in the R package {\it power.ctepd} \citep{powerctepd}. The R scripts
that reproduce the simulation results, figures and example are available from the
corresponding author.

\bibliographystyle{plainnat}
\bibliography{refs}

\clearpage
\section*{Supplementary Material}
\setcounter{table}{0}
\renewcommand{\thetable}{S\arabic{table}}
\renewcommand{\theHtable}{S\arabic{table}}\renewcommand{\theHsection}{S\arabic{section}}

This supplement gives the complete results of the simulation study in Section~4 of the
main text. Each setting used 5000 replicates (Monte Carlo standard error about 0.006 at
power 0.8 and 0.003 at level 0.05), except the pilot study, which used 1000 pilot samples
per setting, and the benchmark of Table~S5, which used 2000 replicates at each of four sample
sizes; Table~S7 is computed exactly, without simulation. Section and equation numbers refer to the main text. Sections~S1 to S4, after
the tables, give details of the software, the size-adjusted power of the Wald tests, a
simulation check of the efficiency relative to least squares and the simulation of the
adjustment for a confounder.

\begin{table}[ht]
\centering
\caption{Simulation under location--scale errors, $Y=\beta_0+\beta_1X+(1+\gamma_1X)\varepsilon$
(Section~4.2). Covariates: binary ($p=0.5$, $\beta_1=0.5$), $N(2,0.5^2)$ ($\beta_1=0.8$) and
$U(0,2)$ ($\beta_1=0.5$). $n$: sample size from the sandwich variance for 80\% power;
$n_{\mathrm{iid}}$: from the iid formula with the error scale at the covariate mean,
$h(\mu)=1+\gamma_1\mu$ (with the scale at $X=0$ instead, the iid formula gives 1.27 to
3.89 times fewer subjects than $n$). Power and type I error of the Wald test with iid or
\texttt{nid} standard errors, and of the rank-score test (rank, \texttt{iid = FALSE}), at $n$;
two-sided $\alpha=0.05$. For normal and uniform covariates the rank test was run at an $n$
that differs from the one shown by at most 4, because $D_1$ is computed by Monte Carlo.}
\footnotesize
\setlength{\tabcolsep}{4pt}\renewcommand{\arraystretch}{0.9}
\begin{tabular}{lllrrrrrrrrr}
\toprule
 & & & & & & \multicolumn{3}{c}{Power} & \multicolumn{3}{c}{Type I error}\\
\cmidrule(lr){7-9}\cmidrule(lr){10-12}
Error & $\gamma_1$ & Covariate & $\tau$ & $n$ & $n_{\mathrm{iid}}$ & iid & nid & rank & iid & nid & rank\\
\midrule
Normal & 0.25 & Binary & 0.25 & 301 & 298 & 0.793 & 0.755 & 0.793 & 0.067 & 0.042 & 0.051\\
 &  &  & 0.50 & 255 & 252 & 0.788 & 0.771 & 0.804 & 0.061 & 0.042 & 0.054\\
 &  &  & 0.75 & 301 & 298 & 0.785 & 0.766 & 0.815 & 0.070 & 0.045 & 0.048\\
 &  &  & 0.90 & 473 & 467 & 0.799 & 0.754 & 0.802 & 0.087 & 0.044 & 0.049\\
 &  & Normal & 0.25 & 209 & 212 & 0.787 & 0.785 & 0.795 & 0.074 & 0.051 & 0.049\\
 &  &  & 0.50 & 177 & 181 & 0.782 & 0.771 & 0.783 & 0.063 & 0.048 & 0.054\\
 &  &  & 0.75 & 209 & 213 & 0.786 & 0.765 & 0.775 & 0.066 & 0.053 & 0.052\\
 &  &  & 0.90 & 326 & 335 & 0.769 & 0.764 & 0.762 & 0.083 & 0.060 & 0.047\\
 &  & Uniform & 0.25 & 274 & 276 & 0.802 & 0.768 & 0.794 & 0.079 & 0.043 & 0.051\\
 &  &  & 0.50 & 231 & 235 & 0.790 & 0.782 & 0.800 & 0.066 & 0.042 & 0.048\\
 &  &  & 0.75 & 273 & 275 & 0.790 & 0.776 & 0.789 & 0.071 & 0.051 & 0.051\\
 &  &  & 0.90 & 429 & 432 & 0.782 & 0.767 & 0.785 & 0.077 & 0.051 & 0.049\\
\midrule
Normal & 0.5 & Binary & 0.25 & 381 & 367 & 0.824 & 0.773 & 0.794 & 0.073 & 0.044 & 0.049\\
 &  &  & 0.50 & 323 & 311 & 0.808 & 0.775 & 0.820 & 0.064 & 0.037 & 0.062\\
 &  &  & 0.75 & 381 & 367 & 0.820 & 0.768 & 0.804 & 0.077 & 0.044 & 0.055\\
 &  &  & 0.90 & 599 & 576 & 0.822 & 0.765 & 0.816 & 0.085 & 0.046 & 0.050\\
 &  & Normal & 0.25 & 360 & 377 & 0.790 & 0.786 & 0.802 & 0.061 & 0.053 & 0.052\\
 &  &  & 0.50 & 310 & 318 & 0.794 & 0.798 & 0.791 & 0.059 & 0.053 & 0.052\\
 &  &  & 0.75 & 361 & 375 & 0.795 & 0.790 & 0.778 & 0.064 & 0.055 & 0.053\\
 &  &  & 0.90 & 567 & 588 & 0.781 & 0.784 & 0.757 & 0.073 & 0.055 & 0.054\\
 &  & Uniform & 0.25 & 385 & 398 & 0.805 & 0.776 & 0.816 & 0.073 & 0.049 & 0.053\\
 &  &  & 0.50 & 327 & 337 & 0.821 & 0.794 & 0.795 & 0.069 & 0.047 & 0.050\\
 &  &  & 0.75 & 387 & 395 & 0.809 & 0.783 & 0.793 & 0.066 & 0.052 & 0.052\\
 &  &  & 0.90 & 607 & 618 & 0.801 & 0.769 & 0.785 & 0.080 & 0.052 & 0.056\\
\midrule
Log-gamma & 0.25 & Binary & 0.25 & 650 & 643 & 0.809 & 0.766 & 0.788 & 0.067 & 0.046 & 0.051\\
 &  &  & 0.50 & 337 & 333 & 0.784 & 0.756 & 0.786 & 0.060 & 0.043 & 0.049\\
 &  &  & 0.75 & 254 & 251 & 0.798 & 0.760 & 0.788 & 0.066 & 0.042 & 0.048\\
 &  &  & 0.90 & 276 & 272 & 0.789 & 0.753 & 0.784 & 0.092 & 0.037 & 0.049\\
 &  & Normal & 0.25 & 453 & 456 & 0.781 & 0.781 & 0.813 & 0.062 & 0.052 & 0.051\\
 &  &  & 0.50 & 234 & 237 & 0.786 & 0.783 & 0.798 & 0.064 & 0.049 & 0.049\\
 &  &  & 0.75 & 175 & 180 & 0.783 & 0.777 & 0.766 & 0.074 & 0.058 & 0.038\\
 &  &  & 0.90 & 193 & 195 & 0.780 & 0.778 & 0.717 & 0.102 & 0.060 & 0.045\\
 &  & Uniform & 0.25 & 591 & 594 & 0.795 & 0.778 & 0.816 & 0.065 & 0.043 & 0.048\\
 &  &  & 0.50 & 306 & 309 & 0.788 & 0.784 & 0.794 & 0.070 & 0.049 & 0.057\\
 &  &  & 0.75 & 231 & 232 & 0.794 & 0.789 & 0.791 & 0.080 & 0.048 & 0.046\\
 &  &  & 0.90 & 250 & 252 & 0.782 & 0.761 & 0.763 & 0.087 & 0.054 & 0.050\\
\midrule
Log-gamma & 0.5 & Binary & 0.25 & 824 & 793 & 0.830 & 0.768 & 0.796 & 0.076 & 0.048 & 0.058\\
 &  &  & 0.50 & 427 & 411 & 0.814 & 0.768 & 0.793 & 0.065 & 0.040 & 0.054\\
 &  &  & 0.75 & 321 & 309 & 0.817 & 0.755 & 0.809 & 0.080 & 0.041 & 0.050\\
 &  &  & 0.90 & 349 & 336 & 0.812 & 0.747 & 0.806 & 0.094 & 0.052 & 0.045\\
 &  & Normal & 0.25 & 778 & 816 & 0.794 & 0.798 & 0.817 & 0.061 & 0.050 & 0.054\\
 &  &  & 0.50 & 402 & 421 & 0.781 & 0.787 & 0.799 & 0.061 & 0.049 & 0.051\\
 &  &  & 0.75 & 304 & 316 & 0.769 & 0.789 & 0.768 & 0.062 & 0.057 & 0.052\\
 &  &  & 0.90 & 332 & 344 & 0.781 & 0.779 & 0.739 & 0.081 & 0.067 & 0.052\\
 &  & Uniform & 0.25 & 836 & 858 & 0.819 & 0.790 & 0.822 & 0.075 & 0.048 & 0.051\\
 &  &  & 0.50 & 435 & 443 & 0.808 & 0.789 & 0.803 & 0.067 & 0.045 & 0.053\\
 &  &  & 0.75 & 326 & 332 & 0.793 & 0.782 & 0.796 & 0.077 & 0.049 & 0.053\\
 &  &  & 0.90 & 354 & 364 & 0.797 & 0.768 & 0.775 & 0.081 & 0.051 & 0.049\\
\bottomrule
\end{tabular}
\end{table}

\begin{table}[ht]
\centering
\caption{Sample size from a pilot estimate of the sparsity, normal kernel (Section~4.4).
Binary covariate ($p=0.5$, $\beta_1=0.5$), 1000 pilot samples of size $r$. $n$: sample size
with the true sparsity; $\hat n$: median over pilots; Power: mean achieved power; $P_{0.7}$:
proportion of pilots with achieved power below 0.7. Bandwidths: the rule of Gong (2016),
$1.5\,\hat\sigma\,r^{-1/5}$, and Silverman's rule, now the default in {\it power.ctepd}.}
\small
\begin{tabular}{llrrrrrrrr}
\toprule
 & & & & \multicolumn{3}{c}{$1.5\,\hat\sigma\,r^{-1/5}$} & \multicolumn{3}{c}{Silverman}\\
$\tau$ & Error & $r$ & $n$ & $\hat n$ & Power & $P_{0.7}$ & $\hat n$ & Power & $P_{0.7}$\\
\midrule
0.5 & Normal & 50 & 200 & 291 & 0.91 & 0.01 & 222 & 0.82 & 0.14\\
 &  & 100 & 200 & 269 & 0.90 & 0.00 & 218 & 0.82 & 0.09\\
 &  & 200 & 200 & 251 & 0.88 & 0.00 & 217 & 0.83 & 0.04\\
 & Cauchy & 50 & 312 & 8288 & 1.00 & 0.00 & 510 & 0.91 & 0.05\\
 &  & 100 & 312 & 10903 & 1.00 & 0.00 & 462 & 0.91 & 0.02\\
 &  & 200 & 312 & 16340 & 1.00 & 0.00 & 425 & 0.89 & 0.01\\
 & Log-gamma & 50 & 264 & 416 & 0.93 & 0.01 & 304 & 0.83 & 0.16\\
 &  & 100 & 264 & 386 & 0.92 & 0.00 & 299 & 0.83 & 0.08\\
 &  & 200 & 264 & 350 & 0.90 & 0.00 & 289 & 0.83 & 0.04\\
\midrule
0.9 & Normal & 50 & 369 & 458 & 0.86 & 0.07 & 358 & 0.77 & 0.32\\
 &  & 100 & 369 & 430 & 0.85 & 0.05 & 354 & 0.77 & 0.27\\
 &  & 200 & 369 & 420 & 0.84 & 0.03 & 354 & 0.78 & 0.21\\
 & Cauchy & 50 & 12236 & 12998 & 0.74 & 0.40 & 5032 & 0.51 & 0.69\\
 &  & 100 & 12236 & 16504 & 0.81 & 0.29 & 6426 & 0.57 & 0.66\\
 &  & 200 & 12236 & 21781 & 0.86 & 0.20 & 7726 & 0.63 & 0.60\\
 & Log-gamma & 50 & 216 & 466 & 0.97 & 0.00 & 280 & 0.87 & 0.06\\
 &  & 100 & 216 & 425 & 0.97 & 0.00 & 269 & 0.87 & 0.01\\
 &  & 200 & 216 & 385 & 0.96 & 0.00 & 254 & 0.86 & 0.01\\
\bottomrule
\end{tabular}
\end{table}

\begin{table}[ht]
\centering
\caption{As Table~S2, with the cubic B-spline kernel.}
\small
\begin{tabular}{llrrrrrrrr}
\toprule
 & & & & \multicolumn{3}{c}{$1.5\,\hat\sigma\,r^{-1/5}$} & \multicolumn{3}{c}{Silverman}\\
$\tau$ & Error & $r$ & $n$ & $\hat n$ & Power & $P_{0.7}$ & $\hat n$ & Power & $P_{0.7}$\\
\midrule
0.5 & Normal & 50 & 200 & 225 & 0.83 & 0.11 & 196 & 0.77 & 0.29\\
 &  & 100 & 200 & 221 & 0.83 & 0.08 & 198 & 0.79 & 0.23\\
 &  & 200 & 200 & 216 & 0.82 & 0.04 & 205 & 0.80 & 0.14\\
 & Cauchy & 50 & 312 & 3477 & 1.00 & 0.00 & 391 & 0.84 & 0.15\\
 &  & 100 & 312 & 5060 & 1.00 & 0.00 & 367 & 0.84 & 0.11\\
 &  & 200 & 312 & 6414 & 1.00 & 0.00 & 359 & 0.84 & 0.07\\
 & Log-gamma & 50 & 264 & 305 & 0.84 & 0.11 & 262 & 0.78 & 0.30\\
 &  & 100 & 264 & 303 & 0.84 & 0.04 & 266 & 0.79 & 0.21\\
 &  & 200 & 264 & 295 & 0.84 & 0.01 & 274 & 0.80 & 0.14\\
\midrule
0.9 & Normal & 50 & 369 & 343 & 0.76 & 0.33 & 288 & 0.70 & 0.51\\
 &  & 100 & 369 & 362 & 0.78 & 0.25 & 319 & 0.73 & 0.41\\
 &  & 200 & 369 & 355 & 0.78 & 0.23 & 325 & 0.74 & 0.38\\
 & Cauchy & 50 & 12236 & 9247 & 0.66 & 0.52 & 4307 & 0.47 & 0.73\\
 &  & 100 & 12236 & 10036 & 0.70 & 0.48 & 5909 & 0.56 & 0.65\\
 &  & 200 & 12236 & 12174 & 0.75 & 0.40 & 7549 & 0.61 & 0.60\\
 & Log-gamma & 50 & 216 & 295 & 0.89 & 0.02 & 208 & 0.78 & 0.28\\
 &  & 100 & 216 & 276 & 0.88 & 0.01 & 208 & 0.78 & 0.25\\
 &  & 200 & 216 & 262 & 0.87 & 0.00 & 212 & 0.79 & 0.17\\
\bottomrule
\end{tabular}
\end{table}

\begin{table}[ht]
\centering
\caption{Adjustment for a confounder $Z$ with $\mathrm{corr}(X,Z)=\rho$ (Section~S4). Binary
$X$ ($p=0.47$, $\beta_1=0.5$), normal $Z$ with coefficient 0.5. $n_0$: sample size without
adjustment; $n$: with \texttt{rho}. Power and type I error of the Wald test (\texttt{nid}
standard errors) in the model with $X$ and $Z$.}
\small
\begin{tabular}{lrrrrrr}
\toprule
Error & $\rho$ & $\tau$ & $n_0$ & $n$ & Power & Type I error\\
\midrule
Normal & 0.3 & 0.50 & 200 & 220 & 0.781 & 0.048\\
Normal & 0.3 & 0.75 & 236 & 260 & 0.773 & 0.050\\
Normal & 0.3 & 0.90 & 371 & 407 & 0.768 & 0.056\\
Normal & 0.5 & 0.50 & 200 & 266 & 0.783 & 0.051\\
Normal & 0.5 & 0.75 & 236 & 314 & 0.779 & 0.049\\
Normal & 0.5 & 0.90 & 371 & 493 & 0.766 & 0.051\\
Log-gamma & 0.3 & 0.50 & 265 & 291 & 0.780 & 0.048\\
Log-gamma & 0.3 & 0.75 & 199 & 219 & 0.789 & 0.047\\
Log-gamma & 0.3 & 0.90 & 216 & 238 & 0.756 & 0.053\\
Log-gamma & 0.5 & 0.50 & 265 & 352 & 0.792 & 0.051\\
Log-gamma & 0.5 & 0.75 & 199 & 265 & 0.778 & 0.061\\
Log-gamma & 0.5 & 0.90 & 216 & 288 & 0.777 & 0.056\\
\bottomrule
\end{tabular}
\end{table}

\begin{table}[ht]
\centering
\caption{Sample size for 80\% power by different methods (Section~4.5 of the main text),
binary ($p=0.5$) and $U(0,2)$ covariates, $\beta_1=0.5$. Benchmark: $n$ at which the Wald
test with \texttt{nid} standard errors has empirical power 0.8 (2000 replicates at each of
four sample sizes, interpolated). Ours: the formula of the main text; iid: the iid
formula; OLS: least squares formula with the quantile effect; OLS$\times\pi/2$: the median
efficiency rule.}
\small
\begin{tabular}{llrrrrrr}
\toprule
Covariate & Error & $\tau$ & Benchmark & Ours & iid & OLS & OLS$\times\pi/2$\\
\midrule
Binary & Normal & 0.50 & 221 & 200 & 200 & 126 & 198\\
Binary & Normal & 0.75 & 261 & 236 & 236 & 126 & 198\\
Binary & Normal & 0.90 & 409 & 369 & 369 & 126 & 198\\
Binary & $t_3$ & 0.50 & 259 & 237 & 237 & 377 & 593\\
Binary & $t_3$ & 0.75 & 400 & 338 & 338 & 377 & 593\\
Binary & $t_3$ & 0.90 & 1239 & 915 & 915 & 377 & 593\\
Binary & Log-gamma & 0.50 & 287 & 264 & 264 & 207 & 326\\
Binary & Log-gamma & 0.75 & 220 & 198 & 198 & 207 & 326\\
Binary & Log-gamma & 0.90 & 247 & 216 & 216 & 207 & 326\\
Binary & Normal, location--scale & 0.50 & 351 & 323 & 311 & 204 & 321\\
Binary & Normal, location--scale & 0.75 & 408 & 381 & 367 & 205 & 323\\
Binary & Normal, location--scale & 0.90 & 653 & 599 & 576 & 204 & 321\\
\midrule
Uniform & Normal & 0.50 & 160 & 150 & 150 & 95 & 150\\
Uniform & Normal & 0.75 & 190 & 177 & 177 & 95 & 150\\
Uniform & Normal & 0.90 & 312 & 278 & 278 & 95 & 150\\
Uniform & $t_3$ & 0.50 & 194 & 179 & 179 & 283 & 445\\
Uniform & $t_3$ & 0.75 & 298 & 254 & 254 & 283 & 445\\
Uniform & $t_3$ & 0.90 & 969 & 687 & 687 & 283 & 445\\
Uniform & Log-gamma & 0.50 & 211 & 198 & 198 & 155 & 244\\
Uniform & Log-gamma & 0.75 & 161 & 149 & 149 & 155 & 244\\
Uniform & Log-gamma & 0.90 & 185 & 162 & 162 & 155 & 244\\
Uniform & Normal, location--scale & 0.50 & 339 & 326 & 335 & 220 & 346\\
Uniform & Normal, location--scale & 0.75 & 406 & 386 & 393 & 220 & 346\\
Uniform & Normal, location--scale & 0.90 & 652 & 605 & 623 & 220 & 346\\
\bottomrule
\end{tabular}
\end{table}

\begin{table}[ht]
\centering
\caption{Other targets (Section~4.1 and Figure~2 of the main text), iid errors, 5000
replicates, Wald test with iid or \texttt{nid} standard errors. Left: two-sided
$\alpha=0.05$, $n$ from the formula for 90\% power, and the empirical power. Right:
one-sided $\alpha=0.05$, $n$ for 80\% power, empirical power and type I error
(single-coefficient designs only).}
\small
\begin{tabular}{llrrrrrrrr}
\toprule
 & & \multicolumn{3}{c}{Two-sided, 90\%} & \multicolumn{5}{c}{One-sided, 80\%}\\
\cmidrule(lr){3-5}\cmidrule(lr){6-10}
 & & & \multicolumn{2}{c}{Power} & & \multicolumn{2}{c}{Power} & \multicolumn{2}{c}{Type I error}\\
Design & $\tau$ & $n$ & iid & nid & $n$ & iid & nid & iid & nid\\
\midrule
Binary $X$, normal error & 0.25 & 315 & 0.884 & 0.861 & 186 & 0.782 & 0.764 & 0.065 & 0.040 \\
 & 0.50 & 267 & 0.881 & 0.872 & 157 & 0.766 & 0.760 & 0.046 & 0.037 \\
 & 0.75 & 315 & 0.881 & 0.884 & 186 & 0.788 & 0.762 & 0.053 & 0.039 \\
Normal $X$, normal error & 0.25 & 557 & 0.893 & 0.892 & 328 & 0.791 & 0.805 & 0.063 & 0.053 \\
 & 0.50 & 472 & 0.897 & 0.897 & 278 & 0.787 & 0.794 & 0.056 & 0.051 \\
 & 0.75 & 557 & 0.895 & 0.889 & 328 & 0.795 & 0.784 & 0.062 & 0.054 \\
Uniform $X$, Cauchy error & 0.25 & 936 & 0.895 & 0.864 & 551 & 0.792 & 0.735 & 0.057 & 0.038 \\
 & 0.50 & 314 & 0.875 & 0.857 & 185 & 0.768 & 0.736 & 0.052 & 0.034 \\
 & 0.75 & 936 & 0.899 & 0.860 & 551 & 0.801 & 0.741 & 0.066 & 0.039 \\
Binary $X$, log-gamma error & 0.25 & 1883 & 0.892 & 0.890 & 1109 & 0.783 & 0.775 & 0.049 & 0.043 \\
 & 0.50 & 974 & 0.890 & 0.881 & 574 & 0.778 & 0.776 & 0.048 & 0.039 \\
 & 0.75 & 731 & 0.890 & 0.880 & 431 & 0.776 & 0.766 & 0.056 & 0.042 \\
Uniform $X$, $X+X^2$ (2 df) & 0.25 & 232 & 0.880 & 0.873 & -- & -- & -- & -- & -- \\
 & 0.50 & 197 & 0.878 & 0.874 & -- & -- & -- & -- & -- \\
 & 0.75 & 232 & 0.880 & 0.871 & -- & -- & -- & -- & -- \\
\bottomrule
\end{tabular}
\end{table}

\begin{table}[ht]
\centering
\caption{Ratio of sample sizes $n_{\mathrm{QR}}/n_{\mathrm{OLS}}$ for the same slope under
iid errors (Section~3.3 and Figure~1 of the main text). Contaminated normal:
$0.9N(0,1)+0.1N(0,9)$; log-exponential: $\log U$ with $U$ standard exponential.}
\begin{tabular}{lrrrrr}
\toprule
 & \multicolumn{5}{c}{$\tau$}\\
Error distribution & 0.1 & 0.25 & 0.5 & 0.75 & 0.9\\
\midrule
Normal              & 2.92 & 1.86 & 1.57 & 1.86 & 2.92\\
Logistic            & 3.38 & 1.62 & 1.22 & 1.62 & 3.38\\
Laplace             & 4.50 & 1.50 & 0.50 & 1.50 & 4.50\\
$t$, 3 df           & 2.86 & 0.94 & 0.62 & 0.94 & 2.86\\
Contaminated normal & 2.53 & 1.25 & 1.00 & 1.25 & 2.53\\
Log-exponential     & 6.08 & 2.45 & 1.27 & 0.95 & 1.03\\
\bottomrule
\end{tabular}
\end{table}
\begin{table}[p]
\centering
\caption{Robustness to misspecified design inputs (Section~4.6 of the main text): error
distribution, nonlinear scale and error shape. The sample size $n$ (plan) is computed by
\texttt{power.rq.test} for 80\% power under the planning model, with $\beta_1=0.5$, binary
($p=0.5$) or $U(0,2)$ covariate and errors scaled to the interquartile range (IQR) of $N(0,1)$;
data are generated from the true model with the same $\tau$-th quantile line. $n$ (true): the
asymptotic sample size under the true model. Power and type I error of the rank-score test
(\texttt{iid = FALSE}) and the Wald test with \texttt{nid} standard errors; 5000 replicates;
two-sided $\alpha=0.05$. Log-exp.: log-exponential (skewed); LS: least squares line; Normal: normal
error with the same IQR as the true error. $^a$Normal error for $X=0$, log-exponential for $X=1$.}
\footnotesize
\setlength{\tabcolsep}{3.5pt}
\begin{tabular}{lllllrrrrrr}
\toprule
 & & & & & \multicolumn{2}{c}{$n$} & \multicolumn{2}{c}{Power} & \multicolumn{2}{c}{Type I error}\\
\cmidrule(lr){6-7}\cmidrule(lr){8-9}\cmidrule(lr){10-11}
Input & Covariate & Truth & Plan & $\tau$ & plan & true & rank & nid & rank & nid\\
\midrule
Error family & Binary & Log-exponential & Normal & 0.50 & 200 & 193 & 0.821 & 0.766 & 0.051 & 0.037\\
 &  &  &  & 0.75 & 236 & 145 & 0.940 & 0.919 & 0.048 & 0.047\\
 &  &  &  & 0.90 & 369 & 157 & 0.988 & 0.982 & 0.047 & 0.037\\
\addlinespace[2pt]
Error family & Binary & $t_3$ & Normal & 0.50 & 200 & 181 & 0.836 & 0.777 & 0.057 & 0.034\\
 &  &  &  & 0.75 & 236 & 277 & 0.699 & 0.653 & 0.044 & 0.032\\
 &  &  &  & 0.90 & 369 & 838 & 0.439 & 0.358 & 0.045 & 0.027\\
\addlinespace[2pt]
Error family & Uniform & Log-exponential & Normal & 0.50 & 150 & 145 & 0.792 & 0.777 & 0.053 & 0.046\\
 &  &  &  & 0.75 & 177 & 109 & 0.935 & 0.925 & 0.052 & 0.048\\
 &  &  &  & 0.90 & 278 & 118 & 0.987 & 0.981 & 0.045 & 0.045\\
\addlinespace[2pt]
Error family & Uniform & $t_3$ & Normal & 0.50 & 150 & 136 & 0.807 & 0.783 & 0.046 & 0.038\\
 &  &  &  & 0.75 & 177 & 208 & 0.701 & 0.654 & 0.054 & 0.044\\
 &  &  &  & 0.90 & 278 & 628 & 0.443 & 0.374 & 0.045 & 0.038\\
\addlinespace[2pt]
Nonlinear scale & Uniform & $h=0.5+0.5X^2$ & Linear (LS) & 0.50 & 161 & 213 & 0.724 & 0.729 & 0.066 & 0.074\\
 &  &  &  & 0.75 & 190 & 251 & 0.702 & 0.723 & 0.076 & 0.079\\
 &  &  &  & 0.90 & 299 & 395 & 0.683 & 0.721 & 0.076 & 0.079\\
\addlinespace[2pt]
Nonlinear scale & Uniform & $h=\exp(0.7(X-1))$ & Linear (LS) & 0.50 & 157 & 176 & 0.776 & 0.762 & 0.065 & 0.061\\
 &  &  &  & 0.75 & 186 & 208 & 0.761 & 0.753 & 0.068 & 0.062\\
 &  &  &  & 0.90 & 292 & 327 & 0.730 & 0.749 & 0.063 & 0.057\\
\addlinespace[2pt]
Error shape & Binary & Normal / log-exp.$^a$ & Normal & 0.50 & 200 & 195 & 0.802 & 0.753 & 0.053 & 0.037\\
 &  &  &  & 0.75 & 236 & 189 & 0.852 & 0.840 & 0.046 & 0.042\\
 &  &  &  & 0.90 & 369 & 262 & 0.886 & 0.869 & 0.053 & 0.043\\
\bottomrule
\end{tabular}
\end{table}

\begin{table}[p]
\centering
\caption{Robustness to a misspecified scale (Section~4.6 of the main text). True model
$Y=0.5X+(1+\gamma_1X)\varepsilon$ with normal errors; the plan uses a different $\gamma_1$ or
iid errors with the error scale at $X=0$ (scale 1) or at the covariate mean
($1+\gamma_1\mathrm{E}X$). Other details as in Table~S8.}
\footnotesize
\setlength{\tabcolsep}{3.5pt}
\begin{tabular}{llllrrrrrr}
\toprule
 & & & & \multicolumn{2}{c}{$n$} & \multicolumn{2}{c}{Power} & \multicolumn{2}{c}{Type I error}\\
\cmidrule(lr){5-6}\cmidrule(lr){7-8}\cmidrule(lr){9-10}
Covariate & Truth & Plan & $\tau$ & plan & true & rank & nid & rank & nid\\
\midrule
Binary & $\gamma_1=$ 0 & $\gamma_1=$ 0.5 & 0.50 & 323 & 198 & 0.950 & 0.934 & 0.050 & 0.039\\
 &  &  & 0.75 & 381 & 234 & 0.946 & 0.936 & 0.049 & 0.045\\
 &  &  & 0.90 & 599 & 367 & 0.944 & 0.930 & 0.055 & 0.046\\
\addlinespace[2pt]
Binary & $\gamma_1=$ 0.5 & $\gamma_1=$ 0.25 & 0.50 & 255 & 321 & 0.720 & 0.654 & 0.056 & 0.043\\
 &  &  & 0.75 & 301 & 379 & 0.722 & 0.658 & 0.051 & 0.039\\
 &  &  & 0.90 & 473 & 597 & 0.714 & 0.652 & 0.051 & 0.043\\
\addlinespace[2pt]
Binary & $\gamma_1=$ 0.5 & iid, scale at $X=0$ & 0.50 & 200 & 321 & 0.635 & 0.553 & 0.061 & 0.039\\
 &  &  & 0.75 & 236 & 379 & 0.600 & 0.540 & 0.050 & 0.042\\
 &  &  & 0.90 & 369 & 597 & 0.624 & 0.542 & 0.058 & 0.042\\
\addlinespace[2pt]
Binary & $\gamma_1=$ 0.5 & iid, scale at $\mathrm{E}X$ & 0.50 & 311 & 321 & 0.790 & 0.749 & 0.050 & 0.038\\
 &  &  & 0.75 & 367 & 379 & 0.808 & 0.756 & 0.056 & 0.043\\
 &  &  & 0.90 & 576 & 597 & 0.796 & 0.742 & 0.055 & 0.046\\
\addlinespace[2pt]
Binary & $\gamma_1=$ 1 & $\gamma_1=$ 0.5 & 0.50 & 323 & 494 & 0.660 & 0.577 & 0.065 & 0.045\\
 &  &  & 0.75 & 381 & 583 & 0.646 & 0.572 & 0.061 & 0.045\\
 &  &  & 0.90 & 599 & 918 & 0.657 & 0.569 & 0.059 & 0.047\\
\addlinespace[2pt]
Binary & $\gamma_1=$ 1 & iid, scale at $X=0$ & 0.50 & 200 & 494 & 0.488 & 0.388 & 0.069 & 0.042\\
 &  &  & 0.75 & 236 & 583 & 0.474 & 0.389 & 0.053 & 0.040\\
 &  &  & 0.90 & 369 & 918 & 0.477 & 0.365 & 0.061 & 0.044\\
\addlinespace[2pt]
Binary & $\gamma_1=$ 1 & iid, scale at $\mathrm{E}X$ & 0.50 & 446 & 494 & 0.784 & 0.732 & 0.070 & 0.042\\
 &  &  & 0.75 & 527 & 583 & 0.798 & 0.742 & 0.057 & 0.043\\
 &  &  & 0.90 & 828 & 918 & 0.810 & 0.736 & 0.062 & 0.048\\
\addlinespace[2pt]
Uniform & $\gamma_1=$ 0 & $\gamma_1=$ 0.5 & 0.50 & 327 & 148 & 0.986 & 0.981 & 0.051 & 0.048\\
 &  &  & 0.75 & 386 & 175 & 0.985 & 0.983 & 0.049 & 0.048\\
 &  &  & 0.90 & 605 & 275 & 0.981 & 0.976 & 0.050 & 0.051\\
\addlinespace[2pt]
Uniform & $\gamma_1=$ 0.5 & $\gamma_1=$ 0.25 & 0.50 & 233 & 325 & 0.665 & 0.645 & 0.049 & 0.043\\
 &  &  & 0.75 & 274 & 385 & 0.635 & 0.621 & 0.051 & 0.047\\
 &  &  & 0.90 & 431 & 605 & 0.621 & 0.597 & 0.047 & 0.048\\
\addlinespace[2pt]
Uniform & $\gamma_1=$ 0.5 & iid, scale at $X=0$ & 0.50 & 150 & 325 & 0.474 & 0.448 & 0.051 & 0.045\\
 &  &  & 0.75 & 177 & 385 & 0.454 & 0.434 & 0.054 & 0.047\\
 &  &  & 0.90 & 278 & 605 & 0.455 & 0.422 & 0.055 & 0.050\\
\addlinespace[2pt]
Uniform & $\gamma_1=$ 0.5 & iid, scale at $\mathrm{E}X$ & 0.50 & 335 & 325 & 0.818 & 0.810 & 0.049 & 0.048\\
 &  &  & 0.75 & 396 & 385 & 0.802 & 0.789 & 0.053 & 0.050\\
 &  &  & 0.90 & 622 & 605 & 0.790 & 0.776 & 0.056 & 0.050\\
\addlinespace[2pt]
Uniform & $\gamma_1=$ 1 & $\gamma_1=$ 0.5 & 0.50 & 329 & 559 & 0.603 & 0.560 & 0.063 & 0.051\\
 &  &  & 0.75 & 385 & 661 & 0.590 & 0.556 & 0.060 & 0.049\\
 &  &  & 0.90 & 606 & 1040 & 0.574 & 0.539 & 0.060 & 0.049\\
\addlinespace[2pt]
Uniform & $\gamma_1=$ 1 & iid, scale at $X=0$ & 0.50 & 150 & 559 & 0.319 & 0.286 & 0.056 & 0.044\\
 &  &  & 0.75 & 177 & 661 & 0.314 & 0.273 & 0.058 & 0.043\\
 &  &  & 0.90 & 278 & 1040 & 0.301 & 0.271 & 0.058 & 0.041\\
\addlinespace[2pt]
Uniform & $\gamma_1=$ 1 & iid, scale at $\mathrm{E}X$ & 0.50 & 594 & 559 & 0.833 & 0.810 & 0.058 & 0.050\\
 &  &  & 0.75 & 702 & 661 & 0.825 & 0.806 & 0.066 & 0.052\\
 &  &  & 0.90 & 1103 & 1040 & 0.825 & 0.810 & 0.061 & 0.049\\
\bottomrule
\end{tabular}
\end{table}

\begin{table}[ht]
\centering
\caption{Sample size from a pilot estimate of the sparsity: kernel estimate (normal kernel,
Silverman's rule) and difference quotient (Hall--Sheather bandwidth), each as a point
estimate and as the bootstrap upper 80\% confidence limit (UL; 200 resamples). Design as
in Table~S2; $\hat n$: median over 1000 pilots; Power: mean achieved power; $P_{0.7}$:
proportion of pilots with achieved power below 0.7. For Cauchy errors at $\tau=0.9$, the
difference quotient gave no finite sample size below $10^6$ in up to 25\% of pilots, which
are left out.}
\label{tab:pilot2}
\footnotesize
\setlength{\tabcolsep}{3pt}
\begin{tabular}{llrrrrrrrrrrrrrr}
\toprule
 & & & & \multicolumn{3}{c}{Kernel} & \multicolumn{3}{c}{Kernel, UL} & \multicolumn{3}{c}{Diff.\ quotient} & \multicolumn{3}{c}{Diff.\ quotient, UL}\\
\cmidrule(lr){5-7}\cmidrule(lr){8-10}\cmidrule(lr){11-13}\cmidrule(lr){14-16}
$\tau$ & Error & $r$ & $n$ & $\hat n$ & Power & $P_{0.7}$ & $\hat n$ & Power & $P_{0.7}$ & $\hat n$ & Power & $P_{0.7}$ & $\hat n$ & Power & $P_{0.7}$\\
\midrule
0.5 & Normal & 50 & 200 & 224 & 0.82 & 0.13 & 280 & 0.90 & 0.02 & 221 & 0.82 & 0.15 & 283 & 0.90 & 0.02\\
 &  & 100 & 200 & 223 & 0.83 & 0.08 & 267 & 0.89 & 0.01 & 215 & 0.81 & 0.12 & 264 & 0.89 & 0.02\\
 &  & 200 & 200 & 216 & 0.82 & 0.04 & 247 & 0.87 & 0.01 & 207 & 0.81 & 0.10 & 247 & 0.87 & 0.02\\
 & Cauchy & 50 & 312 & 504 & 0.91 & 0.06 & 735 & 0.97 & 0.01 & 534 & 0.92 & 0.05 & 826 & 0.98 & 0.00\\
 &  & 100 & 312 & 460 & 0.91 & 0.02 & 606 & 0.96 & 0.00 & 432 & 0.89 & 0.05 & 585 & 0.95 & 0.00\\
 &  & 200 & 312 & 421 & 0.89 & 0.01 & 510 & 0.94 & 0.00 & 372 & 0.85 & 0.04 & 462 & 0.92 & 0.00\\
 & Log-gamma & 50 & 264 & 303 & 0.83 & 0.15 & 388 & 0.91 & 0.02 & 304 & 0.83 & 0.14 & 394 & 0.91 & 0.02\\
 &  & 100 & 264 & 298 & 0.83 & 0.08 & 364 & 0.90 & 0.01 & 292 & 0.82 & 0.12 & 364 & 0.90 & 0.02\\
 &  & 200 & 264 & 286 & 0.83 & 0.05 & 334 & 0.88 & 0.00 & 278 & 0.81 & 0.10 & 334 & 0.87 & 0.02\\
\midrule
0.9 & Normal & 50 & 369 & 344 & 0.76 & 0.33 & 443 & 0.84 & 0.16 & 488 & 0.83 & 0.21 & 609 & 0.89 & 0.11\\
 &  & 100 & 369 & 350 & 0.78 & 0.26 & 440 & 0.85 & 0.09 & 445 & 0.83 & 0.18 & 643 & 0.93 & 0.03\\
 &  & 200 & 369 & 355 & 0.78 & 0.20 & 426 & 0.84 & 0.06 & 418 & 0.82 & 0.16 & 561 & 0.91 & 0.03\\
 & Cauchy & 50 & 12236 & 5206 & 0.51 & 0.69 & 10821 & 0.68 & 0.46 & 53858 & 0.90 & 0.14 & 69716 & 0.92 & 0.11\\
 &  & 100 & 12236 & 6276 & 0.56 & 0.66 & 12902 & 0.73 & 0.41 & 33407 & 0.91 & 0.12 & 77022 & 0.97 & 0.03\\
 &  & 200 & 12236 & 7928 & 0.63 & 0.59 & 14480 & 0.79 & 0.32 & 25132 & 0.90 & 0.13 & 49052 & 0.96 & 0.04\\
 & Log-gamma & 50 & 216 & 279 & 0.87 & 0.06 & 328 & 0.92 & 0.01 & 255 & 0.81 & 0.23 & 334 & 0.89 & 0.09\\
 &  & 100 & 216 & 265 & 0.87 & 0.02 & 308 & 0.91 & 0.00 & 255 & 0.82 & 0.19 & 349 & 0.92 & 0.04\\
 &  & 200 & 216 & 255 & 0.86 & 0.01 & 289 & 0.90 & 0.00 & 234 & 0.81 & 0.19 & 318 & 0.90 & 0.03\\
\bottomrule
\end{tabular}
\end{table}

\clearpage
\renewcommand{\thesection}{S\arabic{section}}\setcounter{section}{0}
\section{Software and design-matrix details}
In \texttt{rqfun}, the argument \texttt{term} gives the number
and type of covariate terms in the model; for example, \texttt{term = c("1", "2", "sqrt")}
implies the model $Q_Y(\tau\mid x_i)=\beta_0+\beta_1x_i+\beta_2x_i^2+\beta_3\sqrt{x_i}$.
The matrix $D_0=\mathrm{E}(\bm X\bm X^\top)$ is computed from closed-form moments
(\texttt{method = "exact"}) when the model has terms $X$, $X^2$ or $X^3$ and the covariate
is normal, uniform or binary, and otherwise by simulation (\texttt{method = "sim"}) from
\texttt{B} random draws of the covariate. The exact method uses the moments
$\mathrm{E}(X^k)$, $k\le6$, which have closed forms for the three distributions. Under
location--scale errors, $D_1$ is exact for a binary covariate and is otherwise computed from
the same random draws, with a normal covariate truncated to $\mu\pm3\sigma_X$. The Monte
Carlo error in $n$ depends on the design: with the default $B=10^5$ draws, it was about 2\%
(coefficient of variation over 10 seeds) for a normal covariate with terms $X$ and $X^2$
under location--scale errors. It can be reduced by increasing \texttt{B}, and a fixed random
seed (\texttt{set.seed}) makes the result reproducible. The closed forms of Section~2.2 of
the main text agree with Monte Carlo evaluation of $D_0$ and $D_1$ from $2\times10^6$ draws
of $X$ (to within 0.3\% for each case with $\bm\gamma=(1,0.5)^\top$, $p=0.3$, $U(0,4)$ and
$N(2,1)$), and $D_0$ agrees with the exact moments in {\it power.ctepd}.

The parameter \texttt{sd} of \texttt{power.rq.test} is the
standard deviation, or scale, of the error distribution and \texttt{dist} is the error
distribution; these should not be confused with those used in constructing the covariate
object. If the residuals of a pilot study are given in place of \texttt{dist}, the sparsity
is estimated by kernel smoothing (\texttt{sparsity = "kernel"}, the default) or by the
difference quotient with the Hall--Sheather bandwidth (\texttt{sparsity = "diffquot"}). The
kernel is chosen by \texttt{kernel.smooth}: the standard normal kernel (\texttt{"norm"}, the
default) or B-spline kernels of increasing order (\texttt{"unif"}, \texttt{"tri"},
\texttt{"quad"} and \texttt{"cubic"}), with bandwidth \texttt{bw}, by default Silverman's
rule. With \texttt{conf = 0.8}, the sample size is based on the bootstrap upper 80\%
confidence limit of the sparsity from \texttt{B.boot} resamples of the residuals.

For the example of Section~5 of the main text, the group densities $f_0$ and $f_1$ of the
fitted log-normals can be entered as the scales of a normal error, $h_g=\phi(\Phi^{-1}(\tau))/f_g$,
which gives $(h_0,h_1)=(38.3, 28.7)$, $(73.1, 57.3)$ and $(130.8, 106.7)$ at $\tau=0.5$, 0.75
and 0.9. With \texttt{x = rqfun(mu = 2045/4381, dist = "bin", pos = 2, term = c("1"))},
\texttt{sd = 1}, \texttt{dist = "norm"} and \texttt{gamma = c(h0, h1 - h0)},
\texttt{power.rq.test} gives $n=571$, 677 and 2728, in each case two more than the asymptotic
sample size in Table~5 of the main text (569, 675 and 2726); the difference is the
small-sample $t$ adjustment of Section~3.1.

The {\it power.ctepd} package is easy to use on computers with R. For users who are not
familiar with R, there is a simpler way to use these tools. We built a
webpage-based calculator using Shiny, a web application framework for R, which is
included in {\it power.ctepd} and started with \texttt{run.rq.app()}. The calculator is
built with two parts: input and output. The left and middle panels take user
inputs and a summary panel shows the results of the calculation. The left panel
creates the covariate object; when a uniform distribution is selected, two more
rows appear for the lower and upper limits, and when two or more covariate terms
are used, the user can choose the terms and the position(s) of the regression
coefficients to be tested. In the middle panel, the user can choose whether a
sample size or a power is needed, and give the significance level, the quantile,
the error standard deviation and a delta for each covariate term. Two options are
available for the error: a distribution, or residuals from a pilot study, in which
case the user uploads the residuals as a single column in a text file and chooses
the kernel and bandwidth for kernel smoothing. The summary panel updates as any of
the inputs is modified.

\section{Size-adjusted power of the Wald tests}
The Wald test with iid standard errors had type I error above 0.05 (Table~2 of the main text and Table~S1),
so its empirical power is not directly comparable with the target. To compare the tests at
the same level, we generated 5000 data sets under $H_0$ and 5000 under $H_1$ at the sample
size of each design in Table~2 of the main text and Table~S1, took as critical value the 95th percentile of
the Wald statistic under $H_0$, and computed the proportion of statistics under $H_1$ above
it (script \texttt{size\_adjusted.R}). Table~\ref{tab:sizeadj} gives the results for the
designs of Table~2. Under iid errors, the size-adjusted power of the iid-standard-error test
was 0.73 to 0.77 for a single coefficient and 0.65 to 0.70 for the two-coefficient design,
below that of the \texttt{nid} test (0.76 to 0.79, and 0.71 to 0.74). In the 48
location--scale settings of Table~S1 it was 0.66 to 0.79, against 0.73 to 0.81 for the
\texttt{nid} test. The apparent power of the iid-standard-error test therefore comes partly
from its inflated type I error, and we do not recommend it.

\begin{table}[ht]
\centering
\caption{Empirical and size-adjusted power of the Wald test with iid and \texttt{nid}
standard errors for the designs of Table~2 of the main text (iid errors, 5000 replicates;
two-sided $\alpha=0.05$). Empirical: from Table~2; adjusted: with the critical value set to
the 95th percentile of the Wald statistic under $H_0$.}
\label{tab:sizeadj}
\small
\begin{tabular}{llrrrrr}
\toprule
 & & & \multicolumn{2}{c}{iid} & \multicolumn{2}{c}{nid}\\
\cmidrule(lr){4-5}\cmidrule(lr){6-7}
Design & $\tau$ & $n$ & Empirical & Adjusted & Empirical & Adjusted\\
\midrule
Binary $X$, normal error & 0.25 & 236 & 0.782 & 0.730 & 0.751 & 0.762\\
 & 0.50 & 200 & 0.765 & 0.767 & 0.759 & 0.791\\
 & 0.75 & 236 & 0.782 & 0.727 & 0.760 & 0.768\\
Normal $X$, normal error & 0.25 & 417 & 0.787 & 0.744 & 0.789 & 0.780\\
 & 0.50 & 353 & 0.789 & 0.755 & 0.776 & 0.784\\
 & 0.75 & 417 & 0.794 & 0.760 & 0.792 & 0.789\\
Uniform $X$, Cauchy error & 0.25 & 700 & 0.791 & 0.743 & 0.735 & 0.782\\
 & 0.50 & 235 & 0.773 & 0.763 & 0.739 & 0.790\\
 & 0.75 & 700 & 0.802 & 0.745 & 0.751 & 0.775\\
Binary $X$, log-gamma error & 0.25 & 1407 & 0.796 & 0.766 & 0.770 & 0.788\\
 & 0.50 & 728 & 0.780 & 0.772 & 0.786 & 0.778\\
 & 0.75 & 547 & 0.787 & 0.739 & 0.783 & 0.764\\
Uniform $X$, $X+X^2$ (2 df) & 0.25 & 177 & 0.775 & 0.651 & 0.761 & 0.708\\
 & 0.50 & 151 & 0.790 & 0.696 & 0.774 & 0.737\\
 & 0.75 & 177 & 0.778 & 0.670 & 0.761 & 0.707\\
\bottomrule
\end{tabular}
\end{table}

\clearpage
\section{Efficiency relative to least squares: simulation check}
To check Figure~1 of the main text, we simulated a binary covariate with iid errors, the
least squares $t$-test at $n_{\mathrm{OLS}}=200$ and the quantile regression test (iid
standard error) at $n_{\mathrm{QR}}$ from the efficiency ratio in Section~3.3. The least
squares power was 0.78 to 0.81. The quantile regression power was 0.77 to 0.80 for all six
error distributions at $\tau=0.9$, and for the normal, logistic, contaminated normal and
log-exponential errors at the median. For the Laplace and $t_3$ errors at the median it
was 0.63 and 0.75, where $n_{\mathrm{QR}}$ is small (100 and 124) and the density has
a sharp peak at the median that the iid standard error estimates with bias. The
efficiency gain of median regression for these errors is real, but it is smaller in
moderate samples than the asymptotic ratio suggests.

\section{Adjustment for a confounder}
This section gives the simulation check of the variance inflation factor $1/(1-\rho^2)$ of
Section~5 and Appendix~A.3 of the main text. With a binary $X$ ($p=0.47$) and a normal confounder $Z$ with $\mathrm{corr}(X,Z)=0.3$
or 0.5, the sample size from \texttt{power.rq.test} with \texttt{rho} was 10\% and 33\%
larger than without adjustment. In 12 settings ($\tau=0.5$, 0.75, 0.9; normal and
log-gamma errors), the model with $X$ and $Z$ had empirical power 0.76 to 0.79 and type I
error 0.047 to 0.061 (\texttt{nid} standard errors; Table~S4).

\end{document}